\documentclass[10pt,journal,letterpaper]{IEEEtran}
\usepackage[T1]{fontenc}
\usepackage{amsmath,amssymb}
\usepackage{graphicx,booktabs,array,tabularx,cite}
\usepackage{stfloats}
\usepackage{needspace}
\usepackage[hidelinks]{hyperref}
\hypersetup{pdftitle={Connectivity-Aware Synthesis for Low-Depth Generation of All Two-Body Parities},pdfauthor={}}
\begin{document}
\title{Connectivity-Aware Synthesis for Low-Depth Generation of All Two-Body Parities}
\author{Chengzhuo~Xu, Zhihao~Liu, and Zhigang~Li%
\thanks{Draft Manuscript, December~2026. (Corresponding author: Zhihao~Liu.)}%
\thanks{Chengzhuo~Xu is with the School of Computer Science and Engineering, Southeast University, Nanjing, 211189, China (e-mail: 230228516@seu.edu.cn).}%
\thanks{Zhihao~Liu is with the School of Computer Science and Engineering, Southeast University, Nanjing, 211189, China and the Key Laboratory of Computer Network and Information Integration (Southeast University), Ministry of Education, Nanjing, 211189, Jiangsu, China (e-mail: liuzhtopic@163.com).}%
\thanks{Zhigang~Li is with the Nanjing Meteorological Bureau, Nanjing, 210019, Jiangsu, China (e-mail: zhigangyangquan@163.com).}}

\maketitle
\setlength{\textfloatsep}{9pt plus 2pt minus 2pt}
\begingroup\let\small\normalsize\begin{abstract}Generating all two-body parities among \(n\) data qubits is a fundamental problem in parity network synthesis, with circuit depth constrained by the underlying hardware connectivity. On a linear nearest-neighbor (LNN) architecture, alternating SWAP matchings give a depth bound of \(3n-2\) CNOT layers. We interpret the updates between successive zigzag spanning lines of an extended Lechner--Hauke--Zoller (LHZ) layout as adjacent exchanges in a list. Each qubit stores the XOR of two consecutive entries, so reversing the list generates every two-body parity. By overlapping selected exchanges with encoding and decoding on disjoint qubits, we obtain an ancilla-free LNN depth bound of \(\lfloor7n/3\rfloor+11\), reducing the leading coefficient from \(3\) to \(7/3\). With \(\sqrt{n/3}+O(1)\) suitably placed clean ancillas, the bound drops to \(2n+\sqrt{4n/3}+O(1)\). On rectangular, honeycomb, and square--octagon lattices, we use couplings outside the traversal path to shorten the encoding and decoding scans. Blocks along the path compute local parities in parallel and pass prefix parities between blocks via their closing edges. For every \(n\), each lattice admits a connected layout of exactly \(n\) qubits in which the two scans together take \(O(\sqrt n)\) layers, giving an ancilla-free CNOT depth bound of \(2n+O(\sqrt n)\).\end{abstract}

\endgroup

\section{Introduction}\label{sec:introduction}

A parity network is a CNOT circuit in which each prescribed input parity appears on a qubit at least once \cite{amy}. We consider all \(\binom n2\) two-body parities, where the parity of inputs \(i\) and \(j\) is their exclusive OR (XOR), \(x_i\oplus x_j\). The target set is the same for every coupling graph. The graph determines which CNOTs may generate the parities and which gates can be applied simultaneously. The order in which the parities appear and the qubits on which they appear are choices available to the synthesis algorithm.

Phase-polynomial synthesis can exploit this freedom to build a circuit directly on the coupling graph \cite{nash}, \cite{meijer}. One strategy selects the next parity by the cost of generating it from the current labels \cite{vandaele}. For two-body parities specified by the edges of a graph, Cao et al. study the minimum CNOT count when the circuit must return every input label to its original position \cite{cao}. Campbell and Dahl include the linear transformation that undoes the final parity encoding in their CNOT counts \cite{campbell}. HOPPS uses a Boolean satisfiability solver to minimize CNOT count or depth for hardware-constrained phase-polynomial circuits, optimizing larger instances block by block \cite{hopps}.

We measure depth in CNOT layers on the physical coupling graph \cite{yuan}. Two gates that share a qubit must occupy different layers, so a gate count alone cannot determine the depth. For both SWAP routing and parity networks, we count all layers needed to generate the parities and coherently recover the input labels up to a known permutation.

One application of parity networks is the simulation of Ising interactions. A local \(Z\) rotation applied when a two-body parity appears supplies the corresponding pair phase \cite{nam}, \cite{cowtan}. The rotation angles can be chosen independently while the CNOT schedule remains fixed. If the phase operator is part of a longer computation, recovering the input labels allows subsequent operations to act on the evolved data. For example, electronic-structure Trotter steps interleave density--density phases with orbital rotations \cite{motta}.

An all-pairs SWAP network brings every pair of inputs to neighboring sites \cite{benjamini}. On a linear nearest-neighbor (LNN) architecture, this can be done by alternating matchings on even and odd edges \cite{kiv}, \cite{hashim}. The CNOTs that swap two inputs also generate their parity. To see the \(3n-2\) bound \cite{wei}, \cite{montanez}, start with the \(n\) alternating matchings that reverse the inputs. Keep the \(n-2\) interior SWAP matchings. In the first and last matchings, apply the same CNOT twice on each matched edge to generate the parity and restore both inputs. Omitting the first set of swaps simply relabels the inputs to the reversal, and omitting the last changes only the output order. The depth is at most \(2+3(n-2)+2=3n-2\). The same bound holds on any coupling graph that contains a Hamiltonian path.

The cost of exchanging two entries depends on what the qubits store. In the Lechner--Hauke--Zoller (LHZ) architecture, each physical qubit stores a pair relation \cite{lhz}, \cite{ender}. Extended parity encodings also admit individual input labels, or singletons \cite{fellner}, \cite{messinger}. Klaver et al. use successive zigzag spanning lines of an extended LHZ layout to apply pair phases \cite{klaver}. On a line, their phase operator takes \(2n-2\) CNOT layers, also obtained for a linear ion-trap device \cite{qccd}. These traversals start and end in a parity basis. The \(2n+2\) layers reported for a Parity Twine chain with a mixer likewise refer to an encoded optimization layer \cite{montanez}. Classical decoding of measurement outcomes cannot supply singletons for the next coherent operation.

The type-I Parity Twine network (PTN) on a line generates all pairs and leaves the adjacent differences of the reversed input list and one endpoint singleton \cite{qce}, \cite{dreier}. For \(n\ge3\), parity generation alone takes \(4n-6\) layers. When decoding overlaps parity generation, the complete circuit takes \(4n-4\) layers \cite{dreier}.

\begin{table*}[!tb]
\centering\let\footnotesize\normalsize\normalsize
\caption{Ancilla-free CNOT depth upper bounds for all pairs with singleton recovery. Patches have equal row and column counts (qubits on grids, cells on the other lattices)}\label{tab:I}
\setlength{\tabcolsep}{2pt}\renewcommand{\arraystretch}{1.12}
\begin{tabularx}{\linewidth}{@{}>{\raggedright\arraybackslash}p{.135\linewidth}>{\centering\arraybackslash}p{.105\linewidth}>{\centering\arraybackslash}p{.16\linewidth}>{\centering\arraybackslash}p{.265\linewidth}>{\centering\arraybackslash}X@{}}\toprule
Coupling graph & Path SWAP \cite{wei} & Our path\newline (Theorem 1) & Our lattice layouts\newline (Appendix~\ref{sec:appendix-coefficients}) & Other constructions\\\midrule
LNN & \(3n-2\) & \(\lfloor7n/3\rfloor+11\) & --- & PTN \(4n-4\) for \(n\ge3\) \cite{dreier}\\
Rectangular grid & \(3n-2\) & \(\lfloor7n/3\rfloor+11\) & \(2n+\tfrac{14}{9}\sqrt n+O(1)\) & Grid SWAP \(7n/2+7\sqrt n+O(1)\).\newline Grid PTN \(6n+O(1)\) \cite{dreier}\\
Honeycomb & \(3n-2\) & \(\lfloor7n/3\rfloor+11\) & \(2n+\tfrac{7\sqrt 2}{3}\sqrt n+O(1)\) & ---\\
Square--octagon & \(3n-2\) & \(\lfloor7n/3\rfloor+11\) & \(2n+\tfrac{5\sqrt2}{3}\sqrt n+O(1)\) & ---\\
\bottomrule\end{tabularx}
\par\smallskip\parbox{\linewidth}{\small Appendix~\ref{sec:appendix-lattices} converts the routing schedule of \cite{wei} to the grid SWAP bound for both even and odd side lengths. Both PTN bounds are as reported in \cite{dreier}. A dash indicates that we list no bound in that category.}
\end{table*}

\Needspace{4\baselineskip}We view the spanning-line updates of \cite{klaver} as adjacent exchanges in a list. Each qubit stores the XOR of consecutive entries. As the list reverses, every pair becomes adjacent and its parity appears on the path. Each matching takes at most two CNOT layers. The challenge is to retain this saving once we include encoding and decoding.

On a line, separate encoding and decoding scans would consume nearly all the layers saved by the faster exchanges. We move selected exchanges before encoding or after decoding. Exchanging two data entries there takes an ordinary three-CNOT SWAP, but the SWAP can run while the scan proceeds elsewhere. This gives an ancilla-free depth bound of \(\lfloor7n/3\rfloor+11\) layers. Restricting ordinary SWAPs to the two ends of the schedule reduces the leading coefficient of the quadratic CNOT count from \(3/2\) to \(19/18\). For \(n\ge60\), we insert \(\sqrt{n/3}+O(1)\) clean ancillas so that shorter scans can run in parallel, giving depth at most \(2n+\sqrt{4n/3}+O(1)\).

On a lattice, extra couplings let us shorten the scans without ancillas. Decoding amounts to computing prefix XORs of adjacent differences \cite{ladner}. We use chains of Hamiltonian blocks to compute local parities in parallel. A short route between the endpoints of each block carries the accumulated parity to the next block. For any \(n\), we choose a connected layout of exactly \(n\) sites on each of the rectangular, honeycomb, and square--octagon lattices. Encoding and decoding together take \(O(\sqrt n)\) layers, giving an ancilla-free depth bound of \(2n+O(\sqrt n)\).

To compare constructions on the same hardware, we also consider complete lattice patches with prescribed boundaries. Within each row of Table~\ref{tab:I}, all circuits use the same sites and no ancillas. Both path schedules apply to every Hamiltonian path used here. We count all CNOT layers through singleton recovery up to a known permutation.

For square grids, \cite{dreier} reports \(6n+O(1)\) for the network with recovery. Its separate analysis of the generator gives \(6n+O(\sqrt n)\), which alone does not establish the constant remainder.

Appendix~\ref{sec:appendix-coefficients} derives our three lattice bounds in Table~\ref{tab:I} by overlapping scans with exchanges. With \(n\) counting qubits, the coefficients of \(\sqrt n\) are \(14/9\) for the stepped grid layout, \(7\sqrt2/3\) for alternating honeycomb blocks and \(5\sqrt2/3\) for two bands on the square--octagon patch.

When the hardware graph itself is a chain of blocks, each block boundary limits how fast independent parities can pass between the two sides. We use this constraint to prove a lower bound of \(2n-8B-8\) for arbitrary ancilla-free CNOT circuits, where \(B\) is the largest block size. Together with our construction, this determines the optimal leading coefficient whenever \(B\), the block count, and the number of vertices outside blocks are all \(o(n)\).

Section~\ref{sec:model} gives the common path encoding. Section~\ref{sec:path} develops the schedule on a line, first without ancillas and then with clean ancillas. Section~\ref{sec:blocks} gives the block construction, proves its asymptotic optimality on the stated chains, and adjusts patch boundaries to obtain layouts for every data size on three lattices.

\section{Synthesis Model and Path Encoding}\label{sec:model}

Let \(H=(V,E)\) be an undirected coupling graph with one physical qubit at each vertex. A CNOT may act in either direction along any edge. Gates in a layer act on disjoint qubits. For a computational basis input \(\lvert x\rangle\) on \(n\) data qubits, the parity label of the qubit at vertex \(v\) is represented by a row vector \(\ell(v)\in\mathbb F_2^n\). Its bit value is \(\ell(v)\cdot x\) \cite{flow}. The initial data labels are the singletons \(q_i=e_i\), \(0\le i<n\). A CNOT adds the control label to the target label over \(\mathbb F_2\) \cite{patel}, \cite{kissinger}. For a prescribed linear map, checking the final matrix suffices \cite{wu}, \cite{shallower}. For a parity network, the intermediate labels matter as well. Each \(q_i\oplus q_j\), \(i<j\), must occur at least once as the entire label of a physical qubit.

With one data qubit per vertex, let \(D(H)\) be the minimum CNOT depth over all circuits on \(H\) that generate every pair and coherently recover the singletons up to a known permutation \(\pi\). Single-qubit gates contribute no CNOT depth. Restoring the original order would also require counting the gates that undo the permutation, for example by routing along matchings \cite{alon}. Physical execution time and fidelity depend on the native gates and device calibration.

Without ancillas, at most \(\lfloor n/2\rfloor\) CNOTs fit in a layer and each writes at most one new pair. For \(n\ge2\), coverage requires at least \(\lceil\binom n2/\lfloor n/2\rfloor\rceil\) layers. With recovery, the last layer leaves only singletons and cannot introduce a new pair. Counting this extra layer gives a lower bound of \(n\) for even \(n\) and \(n+1\) for odd \(n\).

For our constructions, choose a Hamiltonian path in \(H\). This path defines an LNN chain \(P_n\) with physical qubits \(Q_0,\ldots,Q_{n-1}\) in path order. All other edges of \(H\) remain available. For \(Q_k\) at vertex \(v\), write \(\ell_k=\ell(v)\) for its current label and \(\ell_k\cdot x\) for its bit value. Initially \(\ell_k=q_k\). The gate \(\mathrm{CNOT}(Q_i,Q_j)\) updates \(\ell_j\leftarrow\ell_j\oplus\ell_i\). At the output, \(\ell_k=q_{\pi(k)}\). Section~\ref{sec:path}-B handles the additional clean ancillas separately.

A rotation generated by a product of \(Z\) operators can be implemented by computing the corresponding parity \cite{welch}. For an Ising interaction, consider a CNOT prefix \(U\) after which \(Q_k\) carries \(\ell_k=e_i\oplus e_j\). The state \(U\lvert x\rangle\) is an eigenstate of \(Z_k\) with eigenvalue \((-1)^{x_i+x_j}\). For \(R_z(\theta)=\exp(-i\theta Z/2)\), linearity then gives
\begin{equation}
U^\dagger R_z^{(k)}(\theta)U=\exp(-i\theta Z_i Z_j/2).
\label{eq:1}
\end{equation}
Choose one occurrence of each parity and apply the rotation with angle \(\theta_{ij}\) there. The complete circuit acts on arbitrary superpositions as \(P_\pi\prod_{i<j}\exp(-i\theta_{ij}Z_iZ_j/2)\), where \(P_\pi\) is the output permutation of the CNOT network. For \(H_Z=\sum_{i<j}J_{ij}Z_iZ_j\), choosing \(\theta_{ij}=2tJ_{ij}\) implements \(P_\pi\exp(-itH_Z)\) for evolution time \(t\) in units with \(\hbar=1\). A zero coupling lets us omit the rotation while the network still generates the parity.

For circuits that implement only a subset of pair interactions, the CNOT schedule itself can depend on the target pairs. Examples include circuits limited to pairs reachable in two SWAP cycles on Aspen-M-3 \cite{dupont} and SWAP networks or Parity Twine chains tailored to a given interaction graph \cite{montanez}. Depth also depends on the gate set. Jin et al., for example, count CPHASE and SWAP layers on the honeycomb lattice \cite{jin}. We use CNOT layers throughout and require all pairs to appear, irrespective of their rotation angles.

Place the \(n\) singletons in path order and insert a formal zero \(\varnothing=\mathbf0\) in slot \(j\). We call the resulting logical list \(a_0,\ldots,a_n\) the singleton prototype. The zero \(a_j=\varnothing\) occupies a slot in the list but requires no physical qubit. In the encoded basis, the label \(\ell_k\) on \(Q_k\) is the difference \(d_k\) between consecutive entries. The encoding and its inverse are given by
\begin{equation}
\begin{aligned}
\ell_k=d_k&=a_k\oplus a_{k+1},\quad 0\le k<n,\\
a_i&=\bigoplus_{\min(i,j)\le k<\max(i,j)} d_k .
\end{aligned}
\label{eq:2}
\end{equation}
The empty sum is zero. Thus the XOR of all differences between slot \(i\) and the formal zero recovers \(a_i\).

\begin{figure}[!tbp]
\centering\let\footnotesize\normalsize
\makebox[.055\linewidth][l]{\small (a)}\raisebox{-.5\height}{\includegraphics[width=.945\linewidth]{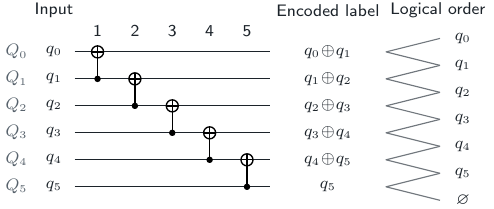}}\par\medskip
\makebox[.055\linewidth][l]{\small (b)}\raisebox{-.5\height}{\includegraphics[width=.945\linewidth]{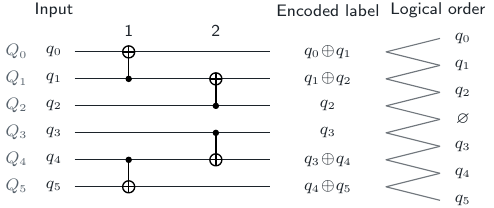}}
\caption{LHZ path encoding. Numbers mark CNOT layers. The branches link each stored difference to its two entries. \textbf{(a)} A single scan runs toward the formal zero at the end of the list. \textbf{(b)} With the zero inside the list, two scans approach it in parallel. In both cases, each qubit next to the zero retains its input label. Reversing the layers decodes the data.}\label{fig:1}
\end{figure}

For example, the list \((q_0,q_1,\varnothing,q_2)\) gives the three labels \((q_0\oplus q_1,q_1,q_2)\). We refer to this \textbf{reversible path basis formed from extended LHZ parity labels} as the \textbf{LHZ path basis}. The reversible map from the input basis to the LHZ path basis is the \textbf{LHZ path encoding}. As Fig.~\ref{fig:1} illustrates, placing the zero inside the list lets two encoding scans proceed in parallel.

\begin{figure}[!tbp]
\centering\let\footnotesize\normalsize
\makebox[.055\linewidth][l]{\small (a)}\raisebox{-.5\height}{\includegraphics[width=.945\linewidth]{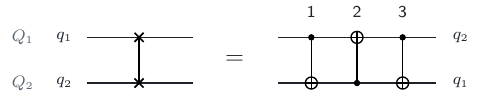}}\par\medskip
\makebox[.055\linewidth][l]{\small (b)}\raisebox{-.5\height}{\includegraphics[width=.945\linewidth]{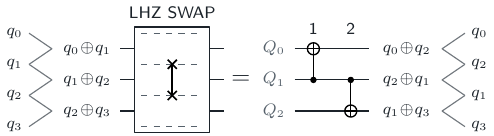}}
\caption{Exchanging \(q_1\) and \(q_2\). \textbf{(a)} An ordinary SWAP takes three CNOT layers. \textbf{(b)} The spanning-line update \cite{klaver} as an LHZ path SWAP. Dashed lines mark the exchanged entries and solid lines carry adjacent differences. Here \(Q_1\) retains the pair parity and controls the two CNOTs on its neighbors.}\label{fig:2}
\end{figure}

We call the exchange of two adjacent entries through their stored differences an \textbf{LHZ path SWAP}. Exchanging \(a_c\) and \(a_{c+1}\) leaves their difference \(d_c\) unchanged. The update rule for the center and its existing neighbors is
\begin{equation}
d'_c=d_c,\qquad d'_{c\pm1}=d_{c\pm1}\oplus d_c.
\label{eq:3}
\end{equation}
A single CNOT from \(Q_c\) to each neighbor suffices (Fig.~\ref{fig:2}). When the centers of a matching all have the same parity, each path edge carries at most one CNOT. The controls retain their labels, so we can execute the gates on even edges in one layer and those on odd edges in another. Thus a whole matching takes at most two CNOT layers.

In Fig.~\ref{fig:2}(a), the first CNOT writes the pair parity on its target. We can apply \(R_z\) there before the second CNOT, including when two identical CNOTs replace the SWAP. In Fig.~\ref{fig:2}(b), the parity is already on the common control. A rotation on that qubit commutes with both CNOTs.

For example, write \(ij=q_i\oplus q_j\) and \(i=q_i\). The spanning line \((23,13,14,04,0)\) in \cite{klaver} corresponds to the list \((2,3,1,4,0,\varnothing)\). Applying \eqref{eq:3} at the even centers gives \((23,24,14,1,0)\), then the odd centers give \((34,24,2,1,01)\). These are exactly the two rounds of CNOTs in that construction. The list tracks the formal zero as it moves from slot 5 to 4 to 3. Moving the formal zero shifts the split between the two scans. The corresponding identity is given in Appendix~\ref{sec:appendix-path}.

To generate all two-body parities, it suffices to reverse the list by adjacent exchanges. Every pair of data entries must cross, and just before they cross, the corresponding qubit already holds their XOR. We alternate the matchings \((0,1),(2,3),\ldots\) and \((1,2),(3,4),\ldots\) on the \(n+1\) slots. Each entry moves to one end, waits one turn, and then moves to its mirror position \cite{kiv}. The \(n+1\) matchings make exactly \(\binom{n+1}{2}\) exchanges, so each pair crosses once. By \eqref{eq:3}, the entire reversal takes at most \(2(n+1)\) CNOT layers. Decoding then recovers the singletons in reverse order.

For a given layout and choice of schedule parameters, the constructions below take \(\Theta(n^2)\) classical time to produce an explicit list of CNOTs grouped by layer. This matches the time required to write the gates (Appendix~\ref{sec:appendix-synthesis}).

\section{Generating All Two-Body Parities on a Line}\label{sec:path}

Placing the formal zero at the center of \(P_n\) lets us encode the two halves of the line in parallel (Fig.~\ref{fig:1}(b)). Encoding and decoding then take \(\lceil n/2\rceil-1\) layers each. Running the three stages in succession gives a depth bound of \(2n+2\lceil n/2\rceil\). The two scans consume almost all the layers saved by using two-layer matchings.

\subsection{Without Ancillas}

As the two scans advance toward the center, they leave encoded differences behind them and untouched singletons ahead. Qubits near the ends can already perform LHZ path SWAPs. Near the center we can start even earlier, by exchanging singletons before the scans reach them.

\begin{figure}[!tbp]
\centering\let\footnotesize\normalsize
\makebox[.055\linewidth][l]{\small (a)}\raisebox{-.5\height}{\includegraphics[width=.945\linewidth]{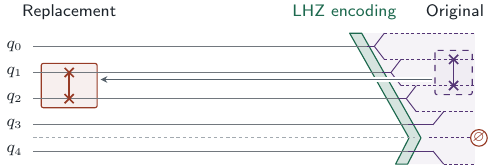}}\par\medskip
\makebox[.055\linewidth][l]{\small (b)}\raisebox{-.5\height}{\includegraphics[width=.945\linewidth]{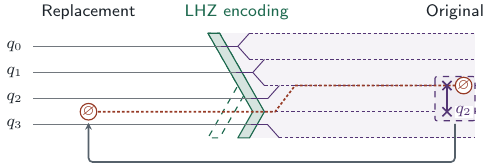}}
\caption{Moving an exchange before encoding (green band). Time runs to the right. Each arrow points from the dashed box marked \emph{Original} to its \emph{Replacement} on the left. \textbf{(a)} The ordinary SWAP of \(q_1,q_2\) can overlap encoding on other qubits. \textbf{(b)} Exchanging \(q_2\) with \(\varnothing\) shifts the split by one slot, preserving data order. The dashed band outlines the original encoder.}\label{fig:3}
\end{figure}

Fig.~\ref{fig:3} shows how to move an exchange ahead of the encoder. Two data entries exchange places by an ordinary SWAP on adjacent qubits. If one entry is the formal zero, we simply shift the split between the scans by one slot. The data stay in place. Reading these identities backward moves exchanges past the decoder.

\begin{figure}[!tbp]
\centering\let\footnotesize\normalsize
\includegraphics[width=\linewidth]{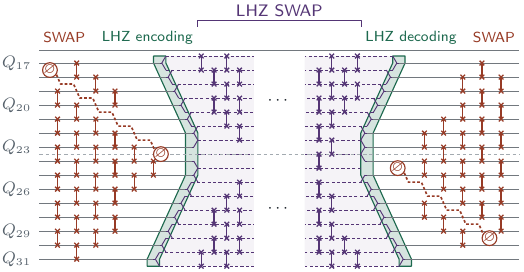}
\caption{Overlapping SWAPs with encoding and decoding (green) on a 48-qubit line. The central window shows \(Q_{17}\) through \(Q_{31}\). Ordinary SWAPs (rust) act on singletons along solid lines. LHZ path SWAPs (purple) exchange entries on dashed prototype tracks. Dashed rust lines trace the formal zero, as in Fig.~\ref{fig:3}.}\label{fig:4}
\end{figure}

The choice of exchanges must preserve the order in which entries meet. If we move an exchange before encoding, we must also move every earlier exchange on either of its slots. At the decoding end the same rule applies in reverse. Fig.~\ref{fig:4} shows how the resulting groups of ordinary SWAPs fit alongside the scans.

\par\addvspace{.55\baselineskip}\noindent\begin{minipage}{\linewidth}\textbf{Theorem 1.} On an LNN architecture with \(n\ge2\) data qubits and no ancillas, the minimum CNOT depth satisfies
\begin{equation}
D(P_n)\le \lfloor 7n/3\rfloor+11.
\label{eq:4}
\end{equation}\end{minipage}\par\addvspace{.55\baselineskip}

\textbf{Proof sketch.} For \(2\le n\le17\), the SWAP bound in Section~\ref{sec:introduction} proves \eqref{eq:4} since \(3n-2\le\lfloor7n/3\rfloor+11\). For \(n\ge18\), we use a modified odd--even transposition sort. Omitting one central comparison and allowing two extra turns lets us position the formal zero near the center at both encoding and decoding.

Fig.~\ref{fig:4} illustrates the timing. A scan takes about \(n/2\) layers to reach the center. At three layers per turn, \(k\approx n/6\) turns of ordinary SWAPs fit near the center during the scan. These turns replace \(2k\) encoded layers with \(3k\) layers. Thus each end adds only \(n/6+O(1)\) layers to a reversal of depth \(2n+O(1)\), giving the coefficient \(7/3\). Appendix~\ref{sec:appendix-path} reduces the timing proof to a finite check independent of \(n\) and derives the constant in \eqref{eq:4}.

For \(n\ge18\), consider only the ordinary data SWAPs in the outermost matching at each end. Two identical CNOTs suffice for each such SWAP. The first generates the parity and the second restores the singletons. This saves one gate per SWAP and changes the output order. To obtain the permutation, apply those first-matching SWAPs to the data list, reverse the list, and apply the corresponding last-matching SWAPs (Appendix~\ref{sec:appendix-path}). Both matchings exclude moves of the formal zero. If the next circuit requires exact reversal, keeping all three CNOTs adds at most one layer at each end.

The alternating SWAP network uses three CNOTs for each of \(\binom n2\) crossings apart from the outermost matchings. Our circuit uses two for each interior LHZ path SWAP. The two end regions together require \(n^2/18+O(n)\) ordinary data SWAPs, giving \(19n^2/18+O(n)\) CNOTs in total (Appendix~\ref{sec:appendix-path}).

\subsection{With Clean Ancillas}

\begin{figure}[!b]
\centering\let\footnotesize\normalsize
\includegraphics[width=\linewidth]{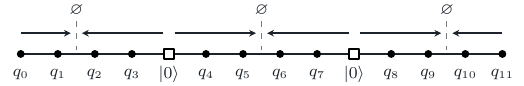}
\caption{Parallel scans toward each formal zero \(\varnothing\). Dots mark data qubits and squares mark clean ancillas, evenly spaced in this example. Reversing the scans restores the input labels and returns each ancilla to \(\lvert0\rangle\) at its original site.}\label{fig:5}
\end{figure}

\par\addvspace{.55\baselineskip}\noindent\begin{minipage}{\linewidth}\textbf{Theorem 2.} For \(n\ge60\), let \(s\) be the largest positive even integer satisfying \(3s(s+8)\le n\). With \(s-1=\sqrt{n/3}+O(1)\) clean ancillas suitably placed among \(n\) data qubits on a line, we can generate all two-body parities in at most \(2n+\sqrt{4n/3}+O(1)\) CNOT layers. The data return to the original data sites in reverse order, and each ancilla returns to \(\lvert0\rangle\) at its original site.\end{minipage}\par\addvspace{.55\baselineskip}

On a line, we can shorten the scans themselves by inserting clean ancillas between data qubits. As in the synthesis of linear maps \cite{moore}, \cite{jiang}, this trades additional qubits for depth. Each ancilla supplies another formal zero. With \(s-1\) ancillas, the \(n+s-1\) physical qubits store the differences of a list with \(n+s\) entries, including \(s\) zeros. Index all physical qubits along the line, including the ancillas. Only data inputs receive singleton labels \(q_i\). Each ancilla starts with label \(\mathbf0\). The \(s\) segments can now be encoded in parallel (Fig.~\ref{fig:5}). Decoding must return the data in reverse order to the original data sites and restore each ancilla to zero in place.

Each segment has two arms, one on either side of its formal zero. A clean ancilla separates consecutive segments. Adding segments shortens the parallel scans but lengthens the list to be sorted.

The sort reverses the data and returns each zero to its prescribed slot. Counting backward from the end, exchanges near a zero start about two turns later for each step inward from an outer segment. This gives the decoder about four extra CNOT layers per step. Overlapping the scans reduces the overhead to about \(2/3\) of the arm length in layers. Each step inward can therefore accommodate six more data qubits per arm. The four extra layers offset their scan cost, keeping the excess depth nearly equal across segments.

With this placement, the depth is at most \(2n+s+n/(3s)+O(1)\) (Appendix~\ref{sec:appendix-ancillas}). The two overhead terms balance near \(s=\sqrt{n/3}\). We take the largest even \(s\) that keeps the shortest nominal arm at least 15 qubits long, leaving room for the exchanges at both ends. This rule applies for \(n\ge60\) and keeps \(s\) within six of the balance point.

\section{Generating All Two-Body Parities on Lattices}\label{sec:blocks}

Along any Hamiltonian path, the scans in Theorem 1 add \(n/3+O(1)\) layers to a reversal of depth \(2n+O(1)\). A lattice offers additional couplings that can shorten these scans.

Prior approaches use these couplings during parity generation. On a square grid, sweeping along rows and exchanging neighboring rows takes \(n/2+O(\sqrt n)\) SWAP layers \cite{wei}. With a four-color decomposition, the CNOT depth bound has leading term \(7n/2\), versus \(3n\) on a path (Appendix~\ref{sec:appendix-lattices}).

Before decoding, the grid PTN uses \(\tfrac{2}{3}n^2+O(n^{3/2})\) CNOTs \cite{dreier}. Our path reversal uses \(n^2-1\), with \(n-1\) gates in two layers for each of the \(n+1\) matchings. Only the encoder and decoder use extra edges.

To parallelize decoding, we divide the path into blocks. By \eqref{eq:2}, the prefix needed to recover a singleton can extend far beyond its block. A coupling between the endpoints of a block lets us pass the accumulated parity to the next block before computing the individual prefixes inside the current one.

\subsection{Encoding on Chains of Hamiltonian Blocks}

\begin{figure}[!ht]
\centering\let\footnotesize\normalsize
\includegraphics[width=\linewidth]{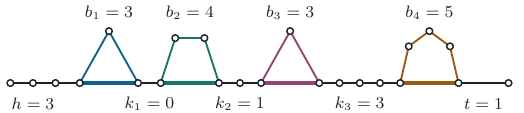}
\caption{A chain of Hamiltonian blocks. The colored path in each block visits all \(b_i\) vertices. The straight edge closes the cycle. Black edges link the blocks through \(k_i\) intermediate vertices and attach the head and tail of lengths \(h,t\).}\label{fig:6}
\end{figure}

Choose \(s\ge1\) disjoint intervals along a Hamiltonian path, where interval \(i\) has \(b_i\ge3\) vertices and a closing edge joining its endpoints. The path and the closing edges form a spanning subgraph that we call a \textbf{chain of Hamiltonian blocks} (Fig.~\ref{fig:6}). Write \(B=\max_i b_i\) for the largest block size. The path has \(h\) vertices before the first block, \(t\) after the last, and \(k_i\ge0\) between blocks \(i\) and \(i+1\). Thus \(L=h+t+\sum_{i=1}^{s-1}k_i\) vertices lie outside the blocks and \(n=L+\sum_i b_i\).

\begin{figure}[!tbp]
\centering\let\footnotesize\normalsize
\makebox[.055\linewidth][l]{\small (a)}\raisebox{-.5\height}{\includegraphics[width=.916\linewidth]{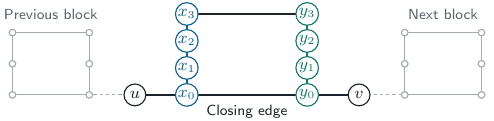}}\par\smallskip
\makebox[.055\linewidth][l]{\small (b)}\raisebox{-.5\height}{\includegraphics[width=.916\linewidth]{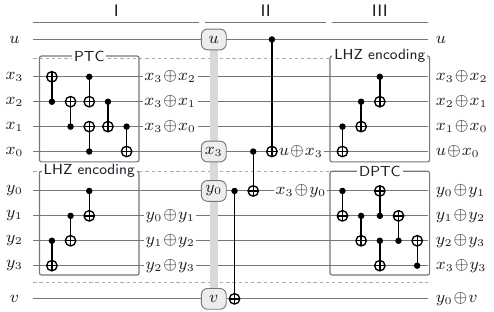}}\par\smallskip
\makebox[.055\linewidth][l]{\small (c)}\raisebox{-.5\height}{\includegraphics[width=.916\linewidth]{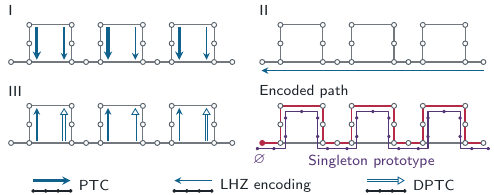}}
\caption{LHZ path encoding on a chain of Hamiltonian blocks. \textbf{(a)} The edge \(x_0y_0\) closes the block. Its neighbors \(u,v\) are intermediate vertices or endpoints of adjacent blocks. \textbf{(b)} Each of stages I and III runs in parallel across half-blocks. Stage II follows the shaded chain from \(v\) toward \(u\). In this example the path starts at \(u\), which retains its singleton. \emph{LHZ encoding} marks the inverse CNOT chain \cite{dreier} that implements the LHZ path encoding within a half-block. \textbf{(c)} The red path stores differences of consecutive entries in the purple prototype. The red dot marks the singleton next to \(\varnothing\).}\label{fig:7}
\end{figure}

\par\addvspace{.55\baselineskip}\noindent\begin{minipage}{\linewidth}\textbf{Theorem 3.} Suppose \(H\) contains a spanning chain of Hamiltonian blocks. With the formal zero at a path end, encoding and decoding each take at most \(B+2s+L+1\) CNOT layers. The full circuit generates all two-body parities without ancillas, recovers the singletons in reverse path order and gives
\begin{equation}
D(H)\le 2n+2B+4s+2L+4.
\label{eq:5}
\end{equation}
If \(B+s+L=o(n)\), the chain alone thus suffices for depth \(2n+o(n)\).\end{minipage}\par\addvspace{.55\baselineskip}

\textbf{Proof.} Decode by computing prefix XORs from the formal zero, reading Fig.~\ref{fig:7}(b) backward. Split each block of size \(b\) in scan order into halves of lengths \(\lfloor b/2\rfloor,\lceil b/2\rceil\). Prepare all halves in parallel. Sweep backward on the first half for suffix XORs. On the second, sweep forward for prefixes, then reverse each CNOT direction in the same edge order. Adding each next prefix to the current one leaves the next input at every site except the exit. The entry and exit hold the respective half totals.

\Needspace{9\baselineskip}The closing edges and joins form a short path on the \(2s+L\) block endpoints and outside vertices. Scan this path in \(2s+L-1\) layers. Let \(C\) be the incoming prefix and \(X,Y\) the parities of the two halves. Adding \(C\) to the entry gives \(C\oplus X\), with \(C=0\) if the block starts the scan. A single CNOT from entry to exit along the closing edge gives \(C\oplus X\oplus Y\) at the exit. The scan can immediately pass this prefix on toward the next block.

Finish all halves in parallel. Undo the suffix sweep, restoring the first-half inputs with the incoming prefix added to the first. Sweep forward for their global prefixes. Sweep backward from the exit on the second half. Each next prefix XORed with the saved next input gives the current prefix.

A sweep on \(m\) sites takes \(m-1\) layers, zero for \(m=1\). In the same edge order, a second sweep starting two layers later finds both endpoints free at each step. Preparation and completion thus take at most \(\lceil B/2\rceil+1\) and \(\lfloor B/2\rfloor+1\) layers. Adding the short scan gives \(B+2s+L+1\). Reverse the decoder to encode. After \(n+1\) matchings of at most two layers each, decode from the opposite end to obtain \eqref{eq:5}.

For an interior zero, run both arms in parallel. If a block is cut, scan each initial fragment directly in at most \(B-2\) layers during preparation, retaining only its far endpoint on the short path. Each arm then has at most \(1+2(s-1)+L\) short-path vertices, versus at most \(2s+L\) without a cut. Preparation takes at most \(B\) layers, giving at most \(B+\lfloor B/2\rfloor+2s+L\) per basis change.

In Fig.~\ref{fig:7}(b), wires also name their input singletons. The path runs through \(u,x_0,\ldots,x_3,y_3,\ldots,y_0,v\). Encoding stages I and III undo completion and preparation, respectively. Stage II reverses the short scan with \(y_0\to v,\ x_0\to y_0,\ u\to x_0\). It crosses \(x_0y_0\) once. Edge \(x_3y_3\) stays idle throughout encoding. Number the wires of each half from top to bottom by \(j\), starting at zero. The Parity Twine Chain (PTC) in stage I sweeps \(j+1\to j\) in increasing \(j\). Two layers later a second sweep starts in the same order with \(j\to j+1\). The Dual Parity Twine Chain (DPTC) in stage III reverses every gate direction in this sequence.

\textbf{Theorem 4.} Let \(G\) consist of the chain in Theorem 3 with arbitrary additional edges within individual blocks. Direct joins are allowed. Every ancilla-free CNOT circuit on \(G\) that generates every original two-body parity as the label of a physical qubit has depth \(d\ge 2n-8B-9\), even with unrestricted final rows. With singleton recovery in any order, \(D(G)\ge 2n-8B-8\).

\textbf{Proof sketch.} At each block endpoint or outside vertex, all transfers between the two sides share one qubit. Tracking the span of past rows on each side shows that a shallow circuit must transmit almost all singleton directions across each such vertex in at least one direction. Where the directions meet, the remaining pairs must appear within an interval of at most \(B\) vertices. Bounding how fast incoming gates can change its row space gives the depth bound in Appendix~\ref{sec:appendix-lower}.

Theorem 4 gives a lower bound of \(2n-o(n)\) whenever \(B=o(n)\). If \(B+s+L=o(n)\), combining this bound with \eqref{eq:5} gives \(D(G)=2n+o(n)\). The spanning chain still gives the upper bound \eqref{eq:5} on a full lattice patch. Edges outside the chain may bypass a separating vertex used in the proof, so the lower bound need not carry over.

\subsection{Lattice Layouts and Depth Bounds}

\begin{figure}[!tbp]
\centering\let\footnotesize\normalsize
\begin{minipage}[b]{.315\linewidth}\centering \includegraphics[width=\linewidth,trim=22 22 22 22,clip]{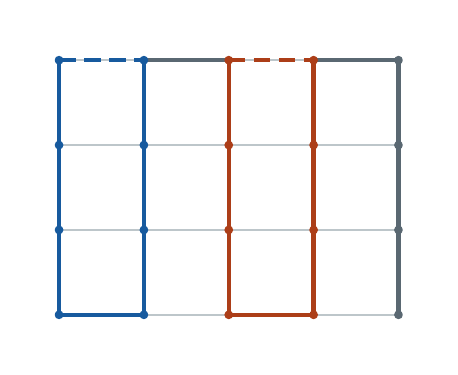}\\[-1pt](a)\\[-1pt]{\small Rectangular grid}\end{minipage}\hfill
\begin{minipage}[b]{.315\linewidth}\centering \includegraphics[width=\linewidth,trim=55 17 55 17,clip]{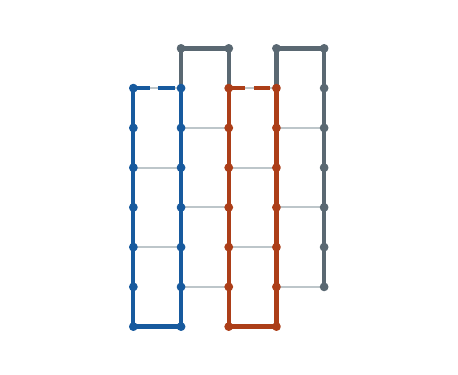}\\[-1pt](b)\\[-1pt]{\small Honeycomb}\end{minipage}\hfill
\begin{minipage}[b]{.315\linewidth}\centering \includegraphics[width=\linewidth,trim=36 17 36 17,clip]{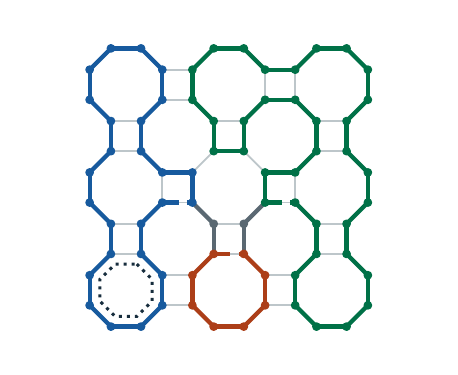}\\[-1pt](c)\\[-1pt]{\small Square--octagon}\end{minipage}
\caption{Block layouts (rows first). (a) \(4\times5\) qubits. (b) \(3\times4\) hexagonal cells. (c) \(3\times3\) disjoint octagons, one outlined by dots. Thick lines trace the Hamiltonian path, with distinct colors for blocks and dark gray outside them. Dashed lines mark direct closing edges. Thin light gray lines show other couplings.}\label{fig:8}
\end{figure}

By \eqref{eq:5}, it suffices to keep \(B+s+L=O(a+b)\) on each complete patch in Fig.~\ref{fig:8}, where \(a\) counts rows, \(b\) counts columns, and \(n\) denotes the number of qubits. In all three layouts a single edge joins the endpoints of each block. On the honeycomb lattice, the choice of endpoints also determines which vertices are available to link successive blocks.

On the rectangular grid \(G_{a,b}^{\mathrm{grid}}\) with \(a\) rows and \(b\) columns of qubits (\(a,b\ge2\)), pair consecutive columns from the left. In each pair, descend the left column, cross at the bottom, and ascend the right column. The top edge closes the block, and the top row links successive blocks. An unpaired column forms the tail. Thus \(n=ab\), \(B=2a\), \(s=\lfloor b/2\rfloor\), and \(L=a(b\bmod2)\).

The unsubdivided honeycomb patch \(G_{a,b}^{\mathrm{hex}}\) of \(a\times b\) hexagons (\(a,b\ge1\)) has \(n=2ab+2a+2b\) qubits. Pair consecutive columns from the left. In each pair, levels \(0\) through \(2a\) form a block closed by the horizontal edge at \(2a\) [Fig.~\ref{fig:8}(b)]. Two vertices at level \(2a+1\) link successive blocks. With \(s=\lfloor(b+1)/2\rfloor\), we obtain \(B=4a+2\) and \(L=2(s-1)+(2a+2)\mathbf1_{b\ {\rm even}}\) (Appendix~\ref{sec:appendix-lattices}).

The square--octagon patch \(G_{a,b}^{\mathrm{oct}}\) contains \(a\times b\) vertex-disjoint octagons (\(a,b\ge3\)), giving \(n=8ab\). We first construct \(s=2b-3\) blocks in a strip three cells high, with one intermediate vertex at each join. Extending the blocks by whole columns of octagons leaves their endpoints and closing edges intact. The resulting layout has \(L=s-1\) and \(B=O(a+b)\) (Appendix~\ref{sec:appendix-lattices}).

\textbf{Corollary 1.} If \(a\) and \(b\) are both \(\Theta(\sqrt n)\), each of the three complete patches admits ancilla-free generation of all two-body parities with singleton recovery in at most \(2n+O(\sqrt n)\) CNOT layers.

\textbf{Proof.} The block and boundary counts in Appendix~\ref{sec:appendix-lattices} give \(2n+O(a+b)\) by \eqref{eq:5} for all admissible dimensions. Here \(a+b=\Theta(\sqrt n)\). Table~\ref{tab:I} takes \(a=b\).

\textbf{Reducing the overhead in Table~\ref{tab:I}.} Equation \eqref{eq:5} adds the depths of encoding, traversal and decoding. Shorter blocks reduce the length of the local scans. Appendix~\ref{sec:appendix-coefficients} also overlaps the scans with exchanges at both ends of the traversal. Suppose \(a,b\) are sufficiently large with bounded aspect ratio. On the honeycomb patch, successive blocks extend alternately below and above a midline, giving at most \(4a+2b/3+O(1)\) layers beyond \(2n\). On the square--octagon patch, we traverse two bands in opposite directions and start the scans along the segments joining them. The overhead is at most \(4a+8b/3+O(1)\) layers in the orientation of Appendix~\ref{sec:appendix-coefficients}. The cell axes may be interchanged.

\begin{figure}[!tbp]
\centering\let\footnotesize\normalsize
\includegraphics[width=.54\linewidth]{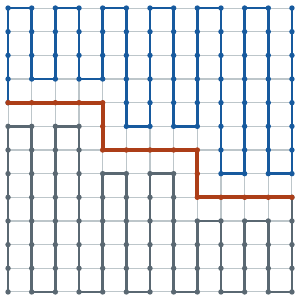}
\caption{Stepped layout for a rectangular grid. The middle path (red) joins the two serpentine bands into a single Hamiltonian path.}\label{fig:9}
\end{figure}

For rectangular grids with \(a\le b\le2a\) and both sides sufficiently large, we replace the column pairs of Fig.~\ref{fig:8}(a) by the stepped path in Fig.~\ref{fig:9}. The middle path separates two bands of nearly equal area. Within each band, neighboring columns compute local parities in parallel. A horizontal scan carries the prefix across each step, and a vertical scan transfers it when the division row changes. Ordinary SWAPs finish last near the split, so the steps shorten the local scans there. Balancing these delays gives an overhead of at most \(7(a+b)/9+O(1)\) layers. Taking \(a=b\) gives the three square-root terms in Table~\ref{tab:I}.

\textbf{CNOT count.} In \eqref{eq:5} each basis change uses \(3(b_i-2)\) gates within the halves of block \(i\) and \(2s+L-1\) along the short path. With \(n^2-1\) gates for reversal, the total is \(n^2+O(n)\). In Appendix~\ref{sec:appendix-coefficients} each data pair still crosses once. Only \(O(\sqrt n)\) turns per end use ordinary SWAPs. Together with \(O(\sqrt n)\) scan layers, each costing \(O(n)\) gates, this gives \(n^2+O(n^{3/2})\) CNOTs.

\Needspace{5\baselineskip}On square grids our depth bound is lower than the grid PTN bound (Table~\ref{tab:I}). Including singleton recovery in both circuits, our CNOT count per pair tends to \(2\), whereas the grid PTN has a limit inferior of \(4/3\) for the same ratio \cite{dreier}.

\textbf{Layouts for a prescribed data size.} So far, the patch dimensions have determined \(n\). We now fix \(n\) and choose the boundary so that the layout contains exactly the required number of sites.

\textbf{Corollary 2.} For every \(n\ge2\), each of the three infinite lattices contains a connected set of exactly \(n\) sites supporting depth \(2n+O(\sqrt n)\) without ancillas.

Appendix~\ref{sec:appendix-size} adjusts the boundary to fit the prescribed \(n\). On the grid we add a partial column to a nearly square rectangle as needed. On the honeycomb and square--octagon lattices, varying the lengths of alternating blocks gives depth at most \(2n+4\sqrt{n/3}+O(1)\).

\Needspace{12\baselineskip}

\section{Conclusion}\label{sec:discussion}

A single reversal of the list generates all two-body parities in \(2n+O(1)\) CNOT layers in the encoded basis. On a line, we overlap exchanges with encoding and decoding to obtain an ancilla-free depth bound of \(\lfloor7n/3\rfloor+11\). For \(n\ge60\), inserting \(O(\sqrt n)\) clean ancillas reduces the leading coefficient to two. On rectangular, honeycomb, and square--octagon lattices, the traversal still uses only path edges. Couplings outside the path shorten the scans, giving an ancilla-free depth bound of \(2n+O(\sqrt n)\) on a connected layout of exactly \(n\) sites on each lattice for every \(n\).

On chains of Hamiltonian blocks, the cost of transmitting independent parities through shared vertices forces the leading coefficient to be at least two whenever \(B=o(n)\). The block scans attain this coefficient if \(s+L=o(n)\) as well. Additional couplings within blocks preserve this conclusion.

On a complete lattice patch, extra couplings can bypass the separating vertices used in the lower-bound proof. Our traversal uses two CNOT layers per path matching and reserves the extra couplings for encoding and decoding. The counting bound in Section~\ref{sec:model} leaves open whether using these couplings during parity generation can reduce the leading coefficient below two.

Extra couplings can also provide alternative routes when some vertices or edges are unavailable. Along a Hamiltonian path in the remaining graph, we can look for blocks. Each chord defines a possible block. Selecting disjoint intervals gives a chain to which \eqref{eq:5} applies with the remaining vertex count and the new block parameters. Appendix~\ref{sec:appendix-synthesis} describes how we compare feasible paths by the depth of their complete schedules.

A separate obstacle arises on an ideal heavy-hex patch obtained by subdividing every edge of a connected honeycomb patch once. Its bipartition has one class of original vertices and one of inserted vertices. Their sizes differ by \(f-1\) for \(f\) bounded faces of the original patch, by Euler's formula. For \(f\ge3\) no Hamiltonian path can alternate between these classes and visit every site. An ancilla-free construction on the entire patch must therefore accommodate the inserted data qubits without relying on a spanning path.

For sparse interactions, prior work selects SWAP layers to route commuting gates on grids \cite{dragoi}. Simply dropping rotations for absent edges still leaves our full reversal in place. For sparse random target graphs, a natural next step is to tailor the difference updates to the required pairs and quantify the resulting depth savings under coherent singleton recovery.

\section*{Acknowledgment}

The authors used OpenAI Codex as an auxiliary tool for literature searches, checking constructions, preparing code and figures, and refining the language and logical flow of the manuscript. All outputs were reviewed and verified by the authors, who take full responsibility for the work.

\begingroup\let\endgroup

\clearpage\appendices

\section{Moving Exchanges Across the LNN Encoder}\label{sec:appendix-path}

For \(2\le n\le17\), we can prove \eqref{eq:4} directly. Reverse the \(n\) singletons by \(n\) alternating matchings, using three CNOTs per SWAP. In the first and last matchings use two identical CNOTs instead, as justified below. The depth is at most \(3n-2\le\lfloor7n/3\rfloor+11\).

For \(n\ge18\), we first show that the modified comparison sequence reverses the list and brings the formal zero to the required splits. We then show that moving exchanges to the circuit ends preserves coverage and that the resulting gates fit the stated depth. Write \(n=6h+r\) with \(0\le r<6\) and \(h\ge3\). Set \(m=\lfloor n/2\rfloor\) and \(\eta=h\bmod2\). Table~\ref{tab:II} specifies the widths \(a,b\) of the two end regions, the first edge color \(C\), and the timing allowances \(u,v\). Let \(z=m-a\), \(q=n-z\), and \(f=q-b+1\). The formal zero starts in slot \(z\) and occupies slots \(m\) and \(f\) at encoding and decoding, respectively. We number turns and CNOT layers from zero.

\begin{table}[!hb]
\centering\let\footnotesize\normalsize\normalsize
\caption{Schedule parameters by residue class. The last column gives the constant added to \(\lfloor7n/3\rfloor\)}\label{tab:II}
\setlength{\tabcolsep}{2pt}\renewcommand{\arraystretch}{1.12}
\begin{tabularx}{\linewidth}{@{}*{6}{>{\centering\arraybackslash}X}c@{}}\toprule
\(r\) & \(a-h\) & \(b-h\) & \(C\) & \(u\) & \(v\) & Constant\\\midrule
0 & 0 & 0 & \(1-\eta\) & 1 & 2 & 9\\
1 & 0 & 1 & \(\eta\) & 2 & 1 & 10\\
2 & 0 & 1 & \(\eta\) & 2 & 1 & 10\\
3 & 0 & 1 & \(1-\eta\) & 3 & 1 & 10\\
4 & 1 & 1 & \(1-\eta\) & 1 & 2 & 10\\
5 & 1 & 2 & \(1-\eta\) & 1 & 2 & 11\\
\bottomrule\end{tabularx}
\end{table}

\textbf{Comparison order.} Give the entries ranks \(0,\ldots,n\) in their initial order, so the formal zero has rank \(z\). At each turn \(t=0,\ldots,n+2\), compare slots \(c,c+1\) for all \(c\equiv z+t\pmod2\). Exchange the entries if their ranks are increasing, skipping only the comparison at \((t,c)=(a,m)\). The ranks fix the circuit independently of the input data.

To prove reversal, replace ranks below \(\kappa\) by zeros and all others by ones, giving \(0^{\kappa}1^{n+1-\kappa}\). Number the ones from the left by \(i\ge1\) and the zeros from the right by \(j\ge1\). The crossing of one \(i\) and zero \(j\) occurs on edge \(\kappa+i-j-1\). Its predecessors are \((i-1,j)\) and \((i,j-1)\) whenever they exist. Without the omission, crossing \((i,j)\) occurs at turn \(\epsilon_\kappa+i+j-2\), where \(\epsilon_\kappa=(\kappa-1-z)\bmod2\). This follows by induction since both predecessor edges have parity opposite to the crossing edge.

If the skipped comparison would have exchanged a zero and a one, they remain adjacent until the same edge is active two turns later. Each subsequent crossing occurs one turn after the later of its predecessors. In the matrix of crossings, the entire rectangle extending down and right from the skipped crossing is thus delayed by two turns. All crossings outside that rectangle keep their original times. Even with this delay, every threshold sequence is in descending order by turn \(n+2\). The ranks must therefore be in reverse order. Since only increasing pairs exchange, each pair crosses exactly once.

\textbf{Trajectory of the formal zero.} The first \(a\) turns precede the skipped comparison. The formal zero moves right from slot \(z\) to slot \(m\) without reaching a boundary. To trace it from the other end, compare the binary sequences at thresholds \(z\) and \(z+1\). They differ only at the entry of rank \(z\). The first threshold incurs no delay, whereas the edge and turn formulas identify \((a+1,1)\) as the delayed crossing at the second threshold. Write \([w]_0^d=\min(d,\max(0,w))\). After turn \(t\), the positions of the \(i\)th one in the two sequences are
\begin{equation}
\begin{aligned}
U_i&=z+i-1-[t-i+1]_0^z,\\
V_i&=z+i-[t-i+2-2\mathbf1_{i\ge a+1}]_0^{z+1}.
\end{aligned}
\label{eq:6}
\end{equation}
Each bracket counts the zeros that this one has crossed.

For the last \(b+1\) positions in reverse time, set \(J=\min(q,t-z-1)\). Table~\ref{tab:II} ensures that \(J\ge a\) throughout this interval. Substituting in \eqref{eq:6} gives \(U_i=i-1\) for \(i\le J+1\), \(V_i=i-1\) for \(i\le J\), and \(V_i=U_{i+1}\) for \(J<i\le q\). The first sequence thus has its extra one at slot \(J\), locating the formal zero. At the start of reverse turn \(s\), we have \(t=n+2-s\). The successive slots are therefore \(q,q,q-1,\ldots,q-b+1=f\).

\textbf{Local identity.} Let \(E_j\) insert the formal zero at slot \(j\) and form \eqref{eq:2}, and let \(X_c\) implement \eqref{eq:3}. Write \(j'\) for the slot of the zero after the exchange. Composing from right to left gives \(X_c E_j=E_{j'}P_{c,j}\), with
\begin{equation}
P_{c,j}=\begin{cases}
 I & j\in\{c,c+1\},\\
 {\rm SWAP}_{g,g+1} & \text{otherwise},
\end{cases}
\label{eq:7}
\end{equation}
where \(g=c-\mathbf1_{c>j}\). Indeed, deleting the zero after the logical exchange gives exactly the data list on the right. For a zero move, \(j'=2c+1-j\), and otherwise \(j'=j\). Inverting the identity gives \(E_j^{-1}X_c=P_{c,j}E_{j'}^{-1}\) at the decoder.

\textbf{Moving exchanges to the circuit ends.} Count turns \(t\) inward from the chosen end, using width \(k=a\) and split \(R=m\) at the head, or \(k=b\) and \(R=f\) at the tail. Move each actual exchange satisfying \(2t+|c-R|<2k\) to that end. Any predecessor sharing a slot occurs at least one turn earlier and has its center at most one slot away. It therefore satisfies the same inequality. The two regions are disjoint because \(a+b<n+3\), and the trajectories above place every zero move up to the respective splits inside them. We can thus move the selected exchanges past disjoint exchanges without changing which entries meet. Applying \eqref{eq:7} in this order leaves just one scan on each arm at the new split. Once we remove the formal zero from the list, each data exchange in an end region becomes an ordinary adjacent SWAP. This SWAP generates the pair parity, just as the central difference in \eqref{eq:3} does for an exchange in the middle.

\textbf{Output permutation.} With three CNOTs per ordinary SWAP, the circuit reverses the data list. In the outermost matching at each end, replace each data SWAP by two copies of the same directed CNOT. The first generates the parity and the second restores the singletons. To track the effect of this change, relabel the inputs of the three-CNOT circuit according to the first matching. Its first SWAPs then leave exactly the labels produced by the two-CNOT replacements. Relabeling preserves the set of all unordered input pairs, so every required parity still appears. At the other end, applying the last matching to the reversed list cancels the final SWAPs of the reference circuit. This gives the output permutation described in Section~\ref{sec:path}.

\textbf{CNOT count.} Reversal exchanges each pair of ranks once. Assigning two gates to each exchange gives \(2\binom{n+1}{2}=n^2+n\). At either end, turn \(t<k\) has \(2(k-t)+O(1)\) centers of the active parity in \(2t+|c-R|<2k\). These intervals lie inside the path for large \(n\). Summing gives \(k^2+O(k)\) positions. Only \(O(n)\) positions in the entire schedule fail to exchange, since the \(n+3\) turns contain at most \((n+3)(n+1)/2\) positions. Exchanges involving the zero, boundary centers with one neighbor, and the outermost matchings each affect only \(O(n)\) gates. Each remaining moved exchange adds one gate. Both scans together use \(O(n)\) gates. The total is \(n^2+a^2+b^2+O(n)=19n^2/18+O(n)\), since \(a,b=n/6+O(1)\).

In the resulting circuit, a data SWAP on \(g,g+1\) uses \(g\to g+1\), its reverse and the first gate again, subject to the outermost replacement. On each arm of split \(R\), the encoder uses \(i+1\to i\) for increasing \(0\le i\le R-2\) or \(i\to i+1\) for decreasing \(n-2\ge i\ge R\). Read the tail schedule backward to obtain the decoder and final exchanges. The following timing preserves this order on each physical qubit.

\textbf{Gate times.} It remains to show that each physical qubit finishes its scan before its first middle exchange, with time measured inward from either end. For a middle exchange, write \(x=c-R\) and \(t=k+\rho\). Set \(\tau=0\) at the head and \(\tau=1\) at the tail. The region and matching conditions give \(2\rho+|x|\ge0\) and \(x+\rho\equiv\tau\pmod2\). Schedule its CNOT on relative edge \(d=x-1\) or \(x\) at time
\begin{equation}
T=3k+w+2\rho+\delta,\qquad \delta=(R+d-C_\tau)\bmod2,
\label{eq:8}
\end{equation}
using \(w=u\), \(C_\tau=C\) at the head and \(w=v\), \(C_\tau=1-C\) at the tail. Each turn has two half-layers, one for each edge parity. This order preserves the sequence of gates on every shared qubit across turns. Since the outermost matching takes two layers, a SWAP at end turn \(k+\sigma\) last uses its two qubits at \(3(k+\sigma)+1\). On each arm, schedule each encoding gate one layer after the latest predecessor on either of its qubits.

For the splits in Table~\ref{tab:II}, each qubit lies on an arm of at least two sites. An encoding edge \(e\) that shares a qubit with the middle gate on \(d\) satisfies \(|e-d|\le1\) and \(e\ne-1\). Without delays, its scan time is \(A(e)=R+e\) on the left arm (\(e\le-2\)) and \(A(e)=n-2-R-e\) on the right (\(e\ge0\)).

To bound delays, consider an exchange moved to an end, with relative center \(y\) and turn \(k+\sigma\). It satisfies \(2\sigma+|y|<0\) and \(y+\sigma\equiv\tau\pmod2\). For a relative zero position \(Z\), the case \(y\le Z\le y+1\) requires no physical SWAP. Otherwise the SWAP acts on edge \(g=y-\mathbf1_{y>Z}\). At the head use \(Z=\sigma\). At the tail it suffices to allow both \(Z=-\sigma\) and \(Z=-\sigma-1\). A delay from \(g\) can enter the scan at any edge \(e'\) within one edge of \(g\). To reach \(e\), that edge must be on the same arm, either at \(e\) or farther from the split. The resulting time at \(e\) is
\begin{equation}
P=3(k+\sigma)+2+|e-e'|.
\label{eq:9}
\end{equation}
The SWAP imposes a wait until the next layer at \(e'\), followed by one layer per edge toward the split. Induction along the arm bounds the gate time by the maximum of \(A(e)\) and all such values of \(P\). This also accounts for a SWAP that acts directly on a qubit of the middle gate, since that qubit participates in the scan.

\textbf{Reducing the timing check to a finite domain.} We must show that \(A(e)<T\) and \(P<T\) for every possible predecessor. By \eqref{eq:8}, it suffices to test the smallest integer \(\rho\ge-\lfloor |x|/2\rfloor\) of the required parity. Dropping the physical boundary constraints only enlarges the set of cases. For the first inequality, suppose \(|x|>8\) and shift \(x,d,e\) four units toward zero. The arm and the edge color stay the same, and both \(A(e)\) and \(T\) increase by four. Repeating this step reduces the first check to \(|x|\le8\).

For the second inequality, subtract \(3k+2\rho+\delta\) from \eqref{eq:9}. Since \(|e-e'|=|e'|-|e|\), \(|e'|\le |y|+2\), \(|x|-|e|\le2\), and \(2\sigma\le-|y|-1\), the difference is at most \(9/2-|y|/2\). A violation requires this difference to reach the allowance \(w\), which is at least one. Hence \(|y|\le7\), so \(|e|\le9\) and \(|x|\le11\). If \(\sigma\le-8\), the difference is at most \(3(-8)+2+9+11<1\). This leaves only \(-7\le\sigma<0\) to check.

For each row of Table~\ref{tab:II} and each value of \(\eta\), take \(h=4-\eta\). This choice covers all sizes because increasing \(h\) by two leaves \(R-3k\), \(n-2-R-3k\), and the parity of \(R\) unchanged. At each end enumerate \(-11\le x\le11\), \(d=x-1,x\), and \(e=d-1,d,d+1\), retaining only edges \(e\) on an arm. The first inequality requires an allowance of at least \(1+A(e)-3k-2\rho-\delta\). The second requires at least \(1+3\sigma+2+|e-e'|-2\rho-\delta\). Maximizing both expressions over the ranges above gives the required allowance. In all 24 cases, the larger maximum equals the entry in Table~\ref{tab:II}, namely \(u\) at the head or \(v\) at the tail. Both strict inequalities therefore hold. Physical boundaries and comparisons already in descending order can only remove gates from this check. An independent script in the accompanying software checks all 24 equalities.

\textbf{Total depth.} The two end schedules must also fit without interfering with each other. From \(|e'|\le|y|+2\), \(|y|\le-2\sigma-1\), and \(\sigma\le-1\), the latest time in \eqref{eq:9} is at most \(3k+2\). Every undelayed scan time is below \(n\), and Table~\ref{tab:II} gives \(3k+3<n\). Thus the \(2(n+3)\) middle layers separate the two ends even if we allow one additional layer for a three-CNOT outer SWAP. Within each stage, matchings and ordered scans enforce the remaining dependencies. To count the layers, substitute \(t=k+\rho\) in \eqref{eq:8}. We obtain \(T=2t+(k+w)+\delta\), so the offset from each end is \(k+w\) layers. With two-CNOT outer matchings, the total depth is \(2(n+3)+(a+u)+(b+v)\). Substitution gives the constants in the last column of Table~\ref{tab:II} and proves \eqref{eq:4}.

\Needspace{10\baselineskip}

\section{A Nonuniform Clean-Ancilla Construction}\label{sec:appendix-ancillas}

\textbf{Placement.} Take \(s\) as in Theorem 2 and write \(N=n+s\). Number the segments from left to right by \(j=0,\ldots,s-1\). Put \(r_j=\min(j,s-1-j)\). A formal zero in logical slot \(z_j\) separates the two arms of segment \(j\). Both have nominal length
\begin{equation}
m_j=M+6r_j,\qquad
M=\frac{\lfloor n/2\rfloor-6\sum_j r_j}{s}.
\label{eq:10}
\end{equation}
Since \(\sum_j r_j=s(s-2)/4\), the condition \(M\ge15\) is equivalent to \(3s(s+8)\le n\). Maximality gives \(n<3(s+2)(s+10)\), so \(M<21+30/s\le36\).

In the left half, start each arm at \(a_j=\lfloor m_j\rfloor\) and give the first \(s(M-\lfloor M\rfloor)<s\) arms one more datum each. Reflect these \(\lfloor n/2\rfloor\) data positions. For odd \(n\) extend the last left arm, which received no extra datum, by one. Thus lengths lie in \(\{a_j,a_j+1\}\) and \(z_j+z_{s-1-j}=N-1\).

\textbf{Physical encoding.} Insert a clean site between consecutive segments in place of the formal zeros. Number sites from \(0\) to \(N-2\). Into each clean site add its right neighbor in layer 0 and its left neighbor in layer 1. Scan toward each \(z_j\), adding each next datum into its predecessor. Both outer arms start in layer 0 by adding the second datum from the outside into the first. This gives all \(N-1\) differences, with boundary XORs at clean sites and singletons next to formal zeros.

\textbf{Sorting with fixed zero destinations.} In the reference list alone, shift each zero \(k_j=\lfloor(m_j-12)/3\rfloor\) slots inward to \(p_j\), keeping the data in order. We have \(k_j\ge1\) and \(3k_j+12\le a_j\le3k_j+14\). Thus \(a_j-k_j\ge14\). Since \(z_{j+1}-z_j\ge a_j+a_{j+1}+1\), even zeros shifted toward one another remain at least 29 slots apart.

Give each zero destination \(p_j\) and each datum in slot \(i\) destination \(N-1-i\). Symmetry of the \(p_j\) makes these destinations distinct. Sort in increasing order, exchanging only inversions at centers \(c\) of parity \((t+\chi)\bmod2\) in turn \(t\), where \(c\) joins slots \(c,c+1\) and \(\chi\in\{0,1\}\). Every data pair crosses once and zeros never cross one another. We locate the first and last \(k_j\) moves of each zero.

Project destinations below \(h\) to 0 and the rest to 1. Number the \(U=N-h\) ones from the right by \(i\), the \(h\) zeros from the left by \(v\), starting at one. A crossing of a 1 initially left of a 0 occurs at center \(c=U-i+v-1\), since the \(U-i\) preceding ones and \(v-1\) preceding zeros then lie to its left. The predecessors \((i-1,v)\) and \((i,v-1)\), when present, occur on edges \(c+1\) and \(c-1\), respectively. Both edges have parity opposite to that of edge \(c\). The crossing therefore occurs one turn after its last predecessor. With no predecessor it starts at an adjacent 10 in turn \(\epsilon=0\) or \(1\). A path from such a start \((i_0,v_0)\) takes \(i+v-i_0-v_0\) steps. Thus every crossing finishes by turn \(N-1\), and all thresholds sort in \(N\) turns.

Let \(d(h)=2\min(\#\{j:p_j<h\},\#\{j:p_j\ge h\})\). For \(h\le N/2\) the string is \(1^U0^h\) with \(d(h)/2\) exceptional zeros in the prefix and their reflected ones in the suffix. At a start ending at exceptional zero \(v\) in slot \(x\), \(i+v=U-x+2v\ge d(h)+1\) by spacing. For a start at slot \(x\) with the \(\nu\)th exceptional one counted from the left in the suffix, the sum is \(d(h)+x-U-2\nu+3\ge d(h)+1\). A start across the cut has sum \(d(h)+2\). Reflection and bit complementation cover the other thresholds. Consequently the crossing time is at most \(i+v-d(h)\). As \(i+v\le N-|c+1-h|\) and the \(p_j\) are at least two slots apart, every actual exchange has reverse turn
\begin{equation}
t_{\rm rev}\ge d(c+1)-2.
\label{eq:11}
\end{equation}
Indeed, \(d\) changes by at most \(u+1\) over \(u\) slots, and every exchange crosses some threshold.

\textbf{Zero trajectories.} Let a star denote the innermost left segment. Since \(k_*\ge s-1\), the two central arms give \((N-1)/2-p_*\ge a_*-k_*+1/2\ge2s+21/2\). For a left zero at \(p=p_j\), all data to its left have larger destinations. It waits \(w=(p-1-\chi)\bmod2\) turns and moves left to slot \(j\), one step per turn. Indeed, each next edge becomes active immediately. Earlier zeros start at most one turn later, are at least 29 slots ahead and stop at smaller indices. Data with smaller destinations start at or beyond \(N-p_*\). They cannot catch a zero moving at full speed and even by turn \(p_*+1\) cannot get left of \(N-2p_*-2>s/2\).

Now this zero is the leftmost 1 at threshold \(h=p\). It has passed all larger data initially to its left, so its remaining moves are crossings \((U,v)\). Here \(d(p)/2=j\). The start across the cut is \((j+1,j+1)\) at turn \(\epsilon\). If turn zero uses centers of parity \(\chi\), then \(\epsilon=(N-p-1-\chi)\bmod2\). The spacing above and the two start formulas put every other start at coordinate sum at least \(2j+4\). For \(v\ge j+1\) the rectangle from the cut start to \((U,v)\) consists entirely of crossings. The longest predecessor path therefore gives turn \(\epsilon+U+v-2j-2\). The last \(k_j\) moves, ending at \(v=p\), are consecutive since \(p-k_j=z_j\ge j\). Reading backward, the initial wait is \(w_j=2r_j+1-\epsilon\). On the right, reflect \(p\) to \(N-1-p\). Since edge \(i\) maps to \(N-2-i\), use \((N-2-\chi)\bmod 2\) for the reflected phase.

\textbf{Separation of segments.} Count turns \(t\) inward from either end, with initial wait \(w\) at that end. For segment \(j\) write \(x=|c-z_j|\) and select exchanges satisfying \(2t+x<2(k_j+w)\). Each predecessor sharing a slot is at least one turn earlier and changes the center by at most one, so it too is selected. Reading inward, the first \(k_j\) moves of zero \(j\) take it to \(z_j\) with \(x\le k_j-(t-w)\). No later move qualifies.

At the head \(x<2k_j+2\). At the tail let \(L\) count the other \(p_i\) between \(z_j\) and \(c\), including endpoints. At least \(r_j\) other zeros lie on each side of \(z_j\), so \(d(c+1)\ge2r_j-2L\). By \eqref{eq:11} and \(w\le2r_j+1\), we get \(x<2k_j+6+4L\). If \(L\ge1\), the first such zero is at least \(a_j+1+14\) slots away and each further one adds at least 29. This contradicts the bound on \(x\). Hence \(t\ge2r_j-2\) and \(x<2k_j+6\).

Both slots are within \(2k_j+6\le a_j-7\) of \(z_j\). This excludes clean sites and makes \(z_j\) the nearest anchor, as adjacent anchors are at least \(2a_j-5\) apart. Another zero cannot enter, since its first move from outside would also have to be selected. With \(k_j<s+6\) and \(w\le s-1\), each end uses fewer than \(2s+6<N/2\) turns.

\textbf{End schedules.} Delete the local zero as in \eqref{eq:7}. If its current slot \(u\) is \(c\) or \(c+1\), update \(u\) to \(2c+1-u\) without a gate. Otherwise use a three-CNOT SWAP on physical edge \(c-\mathbf1_{c>u}\). Earlier deleted zeros and inserted clean sites cancel in this index. Start the SWAP at layer \(3t\) from the head or \(3(t-2r_j+2)\) from the tail. Read the tail schedule in reverse to execute it forward.

For a scan gate on an arm of actual length \(A\), let \(y\) be either endpoint, including a clean site. At the head put \(d=|y-z_j|\). For the control the undelayed layer \(\tau\), counted from zero, is \(A-d\) on interior arms and one or two layers earlier on the outer left or right arm, respectively. The target is one step farther from \(z_j\). Thus \(A-d-2\le\tau\le A-d+1\). At the tail reflect physical \(y\) to \(N-2-y\) and logical \(z_j\) to \(N-1-z_j\). This gives \(d=|y+1-z_j|\), with the reflected arm length still in \(\{a_j,a_j+1\}\).

Let \(\beta=0\) at the head and \(1\) at the tail. Whenever \(|y-c|\le1\), we have \(a_j-x-3-\beta\le\tau\le a_j-x+3+\beta\). For a selected data SWAP put \(\ell=t-w\le k_j-1\). Since \(x\le2k_j-2\ell-1\), a scan touches either site no earlier than \(k_j+10+2\ell-\beta\). The SWAP releases both by \(3\ell+6+6\beta\). The release time minus the scan time is at most \(\ell-k_j-4+7\beta\le-5+7\beta\). At each end delay all scans by the least nonnegative amount that respects these releases. This delay is zero at the head and at most two layers at the tail. Every site used by a selected SWAP participates in a scan.

\textbf{Simultaneous deadlines.} Let \(P_e,Q_e\) count the layers through the last use of either endpoint of physical edge \(e\) in the head and reversed tail scans. For a used middle edge let \(f_e,l_e\) be its first and last forward turns. In \(2N+S\) layers numbered from zero, time \(2t+\lambda_e\) is feasible at both ends exactly when
\begin{equation}
\begin{aligned}
\lambda_e&\ge H_e=P_e-2f_e,\\
S-\lambda_e&\ge T_e=Q_e-2(N-1-l_e)-1 .
\end{aligned}
\label{eq:12}
\end{equation}
Unused edges impose no deadline. From the tail the gate has time \(2(N-1-t)+S+1-\lambda_e\), explaining the unit correction.

At each end let \(j\) denote the segment whose scan gate determines \(P_e\) or \(Q_e\). The two choices may differ. For the corresponding first or last retained exchange, \(c=e\) or \(e+1\), so \(|y-c|\le1\) at either endpoint of \(e\). Including delay and counting through that layer gives \(P_e\le a_j-x+4\) at the head and \(Q_e\le a_j-x+7\) at the tail. For these exchanges \(2t+x\ge2(k_j+w)\), with \(w\ge2r_j\) at the tail. Since \(a_j-2k_j\le m_j/3+28/3\), \eqref{eq:12} gives \(H_e\le m_j/3+40/3\) and \(T_e\le m_j/3-4r_j+46/3\).

\textbf{One schedule for all edges.} Interpolate \(q(z_j)=m_j/3+16\) linearly, extending constantly to the ends. Values at consecutive anchors differ by at most two. Including clean sites, scan endpoints satisfy \(-A-1\le y-z_j\le A\). Reflection sends \(y-z_j\) to \(-1-(y-z_j)\), preserving this interval. Since \(|e-y|\le1\), we have \(|e-z_j|\le a_j+3\). Thus \(|q(e)-q(z_j)|\le2(a_j+3)/(2a_j-5)\le36/25<5/3\). Round by parity,
\begin{equation}
\lambda_e=e+2\left\lfloor(q(e)-e)/2\right\rfloor .
\label{eq:13}
\end{equation}
Since \(q(e)-H_e\ge1\), the integer \(\lambda_e>q(e)-2\) meets the head deadline. The slope has magnitude below one, and rounding loses less than two. Adjacent offsets therefore differ by less than three and, by parity, by exactly one. Take \(S=\max_e(\lambda_e+T_e)\) over used edges. With the tail choice of \(j\), \(\lambda_e+T_e\le2m_j/3-4r_j+33=2M/3+33\).

At \(h=1\) the string \(1^{N-1}0\) has its last crossing at \(c=0\) in turn \(N-2\) or \(N-1\), outside the selected regions. Since \(\lambda_0\ge20\), this gate forces \(D_0=2N+S\ge2N\). By \(m_j\le M+3s-6<3s+30\) and the scan and delay bounds, each end takes at most \(3s+35\) layers. Thus \(6s+70<2N\) separates the ends.

In one turn the controls of \eqref{eq:3} are unchanged and adjacent edges run one layer apart. Across turns, the two-layer increment exceeds the offset difference on shared sites. Thus all data crossings generate their parities, either on the control or in an ordinary SWAP. The inverse reflected scan and the final SWAPs leave the data reversed and the clean sites reflected. Only for odd \(n\) does one site move, by one step at the middle. If \(u\) is the original clean site and \(v\) is now empty, \(u\to v\) followed by \(v\to u\) moves the singleton to \(v\) and clears \(u\).

\textbf{Depth.} Write \(\eta=n\bmod2\) and \(\delta=\sqrt{n/3}-s\). Substituting \eqref{eq:10} and including the alignment gates gives
\begin{equation}
\begin{aligned}
D_0+2\eta&\le 2N+2M/3+35\\
&=2n+\sqrt{4n/3}+\delta^2/s+37-\eta/(3s).
\end{aligned}
\label{eq:14}
\end{equation}
Indeed, \(s+n/(3s)=\sqrt{4n/3}+\delta^2/s\). The bounds on \(n\) give \(0<\delta<6\), so the remainder is bounded independently of \(n\).

\Needspace{10\baselineskip}

\section{Boundary Coordinates and Block Layouts}\label{sec:appendix-lattices}

\textbf{Dependence on the side lengths.} All three layouts satisfy \(B+s+L=O(a+b)\). Substituting in \eqref{eq:5} gives \(D(H)\le2n+O(a+b)\) for all admissible dimensions. Since \(n=\Theta(ab)\), the additive term is \(o(n)\) whenever both dimensions grow. On a strip of fixed width, the same estimate can still give a linear additive term.

For the rectangular SWAP network \cite{wei}, one horizontal sweep of at most \(b-1\) matchings brings every pair of inputs from neighboring rows together. At most \(\lceil(a-2)/2\rceil+1\) such sweeps interleaved with at most \(a-1\) vertical matchings cover all row pairs. The number of SWAP layers thus satisfies \(L_S\le ab/2+O(a+b)\). Color horizontal and vertical edges separately by alternating parity, giving four matchings. At each arrangement, two identical CNOTs per edge expose and restore the pairs of one color in two layers. Consecutive SWAP layers use distinct colors. The next SWAP layer exposes its pairs in three CNOT layers. The preceding color needs no further gates because swapping preserves each unordered pair. Thus the first arrangement costs at most \(3+3\cdot2=9\) layers, each intermediate one \(3+2\cdot2=7\), and the last \(3\cdot2=6\). For \(L_S\ge1\) the sum is \(9+7(L_S-1)+6=7(L_S+1)+1\) CNOT layers, giving the depth bound \(7n/2+O(a+b)\). For \(a=b=d\), \(L_S\le(\lceil d/2\rceil+1)(d-1)\le d^2/2+d\), giving the common bound for both parities in Table~\ref{tab:I}.

\textbf{Honeycomb lattice.} In the brick-wall layout, index columns by \(x=0,\ldots,b\) and levels by \(y=0,\ldots,2a+1\). Remove \((0,2a+1)\) from the first column. From the last column remove \((b,2a+1)\) for odd \(b\) or \((b,0)\) for even \(b\). Keep all available vertical edges and connect \((x,y)\) to \((x+1,y)\) whenever \(x+y\) is even. For each even \(x<b\), follow column \(x\) from \(2a\) to 0, cross to \(x+1\), and return to \(2a\). Both horizontal edges at 0 and \(2a\) exist. The latter closes this \(4a+2\) vertex block. To reach the next block, ascend one level, cross from the odd column at \(2a+1\), then descend one level. Each join uses two intermediate vertices.

For odd \(b\) this exhausts the patch. For even \(b\) leave the last block via \((b-1,2a+1)\), cross to \((b,2a+1)\) and descend to \((b,1)\). This tail has \(2a+2\) vertices. These counts give \(n=s(4a+2)+L\).

\textbf{Square--octagon lattice.} Index the vertices by \(0\le x<2b,\ 0\le y<4a\) and join consecutive levels in each column. From an even column \(x\), horizontal edges run to the right at levels \(y\bmod4\in\{0,3\}\). From an odd column they run to the right at residues 1 and 2. Begin with a strip three cells high and write \(W=2b\) for its width in vertices. The connectors are \((x,4)\) for \(2\le x\le W-3\). For each consecutive pair of connectors, let \(x\) denote the left column and trace a cycle around a two-column rectangle. For even \(x\), the rectangle spans levels 0 through 3 and both block endpoints lie at level 3. For odd \(x\), it spans levels 5 and 6 and the endpoints lie at level 5. Remove the horizontal edge between the endpoints to obtain the block path. A vertical edge links each endpoint to its connector.

The left end path starts at \((1,5)\), follows column 1 in decreasing order of \(y\) to \((1,0)\), then crosses to \((0,0)\). It follows column 0 to level 7 and continues through \((1,7),(1,6),(2,6),(2,5)\). Its endpoints are adjacent. Reflect this path and reverse its direction to obtain the right end path.

The unused sites at levels 7 through 11 form a band. For each column pair starting at an even column, form a cycle that ends at level 11. Start at level 7 for interior pairs and level 8 for the two outermost pairs. Divide the column pairs into two contiguous groups whose sizes differ by at most one. Within each group, splice adjacent cycles by replacing their facing vertical edges between levels 9 and 10 with two horizontal edges. To attach each resulting cycle to its end path, replace the facing horizontal edges at levels 7 and 8 with two vertical edges. The strip now contains \(b-2\) eight-vertex blocks, \(b-3\) four-vertex blocks, two end blocks, and \(2b-4\) connectors.

To extend the strip to height \(a\), attach \(a-3\) octagons to the level-zero edge in each selected cell column. At each cell boundary, replace the two facing cycle edges with the edges joining their corresponding endpoints. This inserts the next octagon without moving either endpoint of the block. The \(b\) insertion edges lie in distinct blocks. In a group of \(t\) column pairs, the end block starts with \(10t+16\) vertices and gains \(8(a-3)\) vertices. Thus \(B\le 8(a-3)+10\lceil b/2\rceil+16\), with \(s=2b-3\) and \(L=s-1\). Translating the original strip by a multiple of four levels preserves the horizontal edge rule, so the extended layout covers every vertex of the specified open patch.

\Needspace{10\baselineskip}

\section{Square-Root Coefficients in Table~\ref{tab:I}}\label{sec:appendix-coefficients}

\textbf{Combining the scans with exchanges.} At each end put a nonnegative coordinate \(x\) on the path, zero at the split and changing by at most one per edge. Choose a nonnegative allowance \(\Delta(u)\) at each site so that in the encoder every chain of gates linked by shared qubits from \(u\) to \(v\) has length at most \(x(u)-x(v)+\Delta(u)+O(1)\). Include chains of length zero. Read the decoder backward for the second end. Set
\begin{equation}
Q=\max_u(x(u)+\Delta(u)),\quad
J=\max_u(\Delta(u)-x(u)/2).
\label{eq:15}
\end{equation}
The layouts below have \(Q=O(\sqrt n)\).

Move exchanges with \(2t+x(c)<2k\) to this end, using three CNOTs per data SWAP. The selection is closed under predecessors. In the lists specified below, the zero reaches the split in \(k\) turns, including any initial wait. Its moves are selected since their centers are within \(k-t\) steps of the split. A qubit \(u\) is released by \(\max(0,3k-3x(u)/2)+O(1)\) since deleting the zero shifts a data edge by at most one. Run encoder gates as soon as their predecessors finish. Adding the chain length and maximizing over \(u\) gives completion at \(v\) by \(\max(Q,3k+J)-x(v)+O(1)\). Retained exchanges first use \(v\) at nominal time at least \(2k-x(v)-O(1)\). Thus each end adds at most
\begin{equation}
\max(Q-2k,k+J)+O(1)
\label{eq:16}
\end{equation}
layers to \(2n+O(1)\). The end operations occupy only \(O(\sqrt n)\) layers from each end. Coverage and reversal follow from \eqref{eq:7}.

\textbf{Half-block scans with an interior split.} Use the decoder of Theorem 3 with the split at a join. Its parallel preparation and completion each take at most \(B/2+O(1)\) layers. Here we bound the dependencies of these scans to apply \eqref{eq:16}.

Leave the two outer terminal chains off the short path. Each has at most \(B/2+O(1)\) vertices in the layouts considered here. From the last block exit on each arm, scan that terminal chain during completion, staggering the two uses of the exit by one layer.

Let \(W\) count the closing and joining edges on this short path. For \eqref{eq:17}, require a split within \(O(1)\) edges of its midpoint. Measure \(x\) outward along this shorter path, interpolate across each block and extend constantly on the terminal chains. In reverse order a dependency crosses at most one completion, a contiguous part of this path in reverse edge order and one preparation. Within a block \(x\) varies by at most one. Thus \eqref{eq:15} applies with \(\Delta=B\), \(Q=B+W/2+O(1)\), \(J=B\). For widths \(k=W/6+O(1)\) satisfying the split condition below, \eqref{eq:16} gives
\begin{equation}
D\le 2n+2B+W/3+O(1).
\label{eq:17}
\end{equation}

\begin{figure}[!tbp]
\centering\let\footnotesize\normalsize
\begin{minipage}[b]{.49\linewidth}\centering \includegraphics[width=\linewidth]{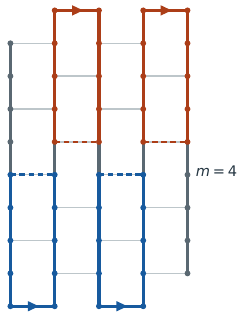}\\[-1pt](a)\end{minipage}\hfill
\begin{minipage}[b]{.49\linewidth}\centering \includegraphics[width=\linewidth]{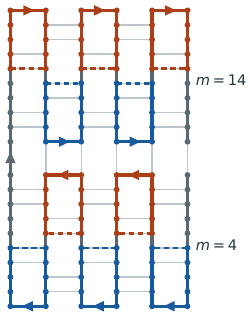}\\[-1pt](b)\end{minipage}
\caption{Hamiltonian paths for the refined layouts. (a) Alternating blocks on \(4\times4\) hexagons. (b) Two bands on \(5\times3\) octagons, joined at column zero. Arrows follow the path. Blue and orange blocks extend below and above the gap between levels \(m\) and \(m+1\), respectively. Dashed edges close the blocks. Dark gray marks joins and end segments, light gray the remaining couplings. The band boundary \(y_{\mathrm{cut}}=10\) specifies the geometry only. No decoder split is shown.}\label{fig:10}
\end{figure}

Let \(R\) count the sites before the split. Choose a width \(k_0\) with \(p=R+k_0<n/2\). In \eqref{eq:17} use \(k_0=W/6+O(1)\). The two-band layout below uses \eqref{eq:16} directly with a different width. Insert a zero at \(p\), give it destination \(p\), and send the data in reverse order to the remaining slots. Sort as in Appendix~\ref{sec:appendix-ancillas}, starting with the edge on its left. The zero moves left to slot zero since smaller destinations start at or beyond \(n-p+1\). At threshold \(p\) the binary string is \(1^{n+1-p}0^p\). The last \(p\) moves of the zero are the consecutive crossings of the leftmost 1, ending in turn \(n-1\) or \(n\). Thus the head width \(k_0\) and tail width \(k_0+(n\bmod 2)\) give the same split \(R\).

\textbf{Honeycomb.} Here and for the two bands assume \(a,b\) grow with bounded aspect ratio. Use the coordinates of Appendix~\ref{sec:appendix-lattices} and set \(m=2\lfloor a/2\rfloor\). For \(0\le x<b\), traverse column \(x\) from \(m\) down to 0 for even \(x\), or from \(m+1\) up to \(2a+1\) for odd \(x\). Cross and return on column \(x+1\). Both horizontal edges exist by parity. A vertical edge joins consecutive blocks [Fig.~\ref{fig:10}(a)]. The unused end segments run from \(m+1\) to \(2a\) on the left and on the right for odd \(b\), or from 1 to \(m\) on the right for even \(b\). This accounts for both missing corners. Thus \(B=2a+O(1)\), \(W=2b-1\), and each end has \(a+O(1)\) sites. Alternating block lengths differ by at most four. A central join therefore misses the data midpoint by \(O(a)\) sites. Moving a bounded number of joins left ensures \(R+k_0<n/2\). Equation \eqref{eq:17} gives excess \(4a+2b/3+O(1)\), hence coefficient \(7\sqrt2/3\) for \(a=b\) and \(n=2a^2+4a\).

\textbf{Square--octagon.} Divide the levels at \(y_{\mathrm{cut}}=4\lfloor a/2\rfloor+2-4j\) for a bounded nonnegative integer \(j\). In each band \([l,u]=[0,y_{\mathrm{cut}}-1]\) or \([y_{\mathrm{cut}},4a-1]\), set \(m=l+4\lfloor(u-l)/8\rfloor\). For each \(0\le x<2b-1\), traverse levels \(m\) down to \(l\) or \(m+1\) up to \(u\), cross and return on the next column. Descend on even columns in the lower band and odd columns in the upper band. The horizontal edges at both ends have residues 0 and 1 for the lower downward and upward blocks, respectively, and 2 and 3 for the upper ones. These are precisely the allowed edges of Appendix~\ref{sec:appendix-lattices}. Vertical joins connect successive blocks. In each outer column the lower band leaves levels \(m+1\) through \(u\), the upper band \(l\) through \(m\), using the respective midlines. Include these end segments and traverse the lower band from right to left, crossing at column zero from \(y_{\mathrm{cut}}-1\) to \(y_{\mathrm{cut}}\) to traverse the upper band from left to right [Fig.~\ref{fig:10}(b)].

Split halfway along the two joined left segments. Each arm starts with \(a+O(1)\) sites before the first block, traverses \(2b-1\) blocks along \(4b-3\) closing and joining edges, and ends with \(a+O(1)\) sites. Here \(B=2a+O(1)\). Increase \(x\) by one per initial edge and continue along the compressed path as above. In the reversed decoder, a dependency starting at least two edges before the first entry can move outward by at most one edge on that segment, after which the scan cannot continue. Thus it needs \(\Delta=0\) there. Allow \(\Delta=B\) at the adjacent site and thereafter. Hence \(Q=3a+4b+O(1)\) and \(J=3a/2+O(1)\). Choose \(k_0=(Q-J)/3+O(1)\). The left segments differ by \(O(1)\), so \(R=2b y_{\mathrm{cut}}+O(1)\). Increasing \(j\) by one reduces this by \(8b+O(1)\). A bounded number of steps suffices for \(R+k_0<n/2\). Summing \eqref{eq:16} at both ends gives excess \(2(Q+2J)/3+O(1)=4a+8b/3+O(1)\). For \(a=b\), \(n=8a^2\) gives coefficient \(5\sqrt2/3\).

For rectangular patches one may exchange the cell axes. Number the sites within a cell from zero in the order \((0,0),(1,0),(1,1),(1,2),(1,3),(0,3),(0,2),(0,1)\). Transpose the cell indices and map local index \(i\) to \(7-i\). This reverses each cycle and maps the upper interface \(5,4\) to the right interface \(2,3\), with the neighboring \(0,1\) mapped to \(7,6\). Thus the excess is at most \(4\min(a,b)+(8/3)\max(a,b)+O(1)\).

\textbf{Rectangular grid.} To exploit additional horizontal edges, Table~\ref{tab:I} uses a stepped path in place of the simple column pairs of Fig.~\ref{fig:8}(a). We give the construction for \(a\le b\le2a\) with both sides large. Let \(w\) be the largest odd integer at most \(b\), \(e=b-w\), \(p\) an even integer nearest \(w/3\), \(q=w-1-p\), and \(I=q-p\). Choose \(h_{\mathrm{low}}\) nearest \((a+b)/6\) in \([1,\lfloor(a-1)/2\rfloor]\), restricted to odd integers if \(e=1\). Put \(h_{\mathrm{high}}=a-1-h_{\mathrm{low}}\). For columns \(0,\ldots,w-1\), set the upper heights \(h_j=h_{\mathrm{low}}\) through \(p\), then \(h_{\mathrm{high}}\) after \(q\), with \(h_w=h_{\mathrm{high}}\).

Use the floor then ceiling of \(h_*=(a-1)/2-e(h_{\mathrm{high}}-h_{\mathrm{low}})/(2I)\) in the middle \(I\) columns. This average lies between \(h_{\mathrm{low}}\) and \(h_{\mathrm{high}}\) since \(I\ge e\). Switch after an even column to approximate \(Ih_*\) within one in total, since moving the switch changes the sum by two. In column \(j\), rows \(h_j\) through \(h_{j+1}\) form a connected path across the grid. Above it, snake from left to right starting upward. Below it, snake from right to left starting downward. Height changes occur at turns on the outer boundary. Join the reversed upper path to the middle path and then the lower path (Fig.~\ref{fig:9}).

If \(e=1\), double the last column. Traverse each row of the two columns as a pair, alternating direction and extending the middle path by one site. The upper traversal enters on the left, the lower on the right and exits on the left since \(h_{\mathrm{low}}\) is odd. The upper area minus the lower area is \(2\sum_{j=p+1}^q(h_j-(a-1)/2)+e(h_{\mathrm{high}}-h_{\mathrm{low}})\), of magnitude at most two. Hence the two splits in Appendix~\ref{sec:appendix-path} with equal end widths, \(\lfloor n/2\rfloor\) and \(n-\lfloor n/2\rfloor+1\), lie within constant distance of the middle of this path. Each half has length \(M=(a+b)/2-h_{\mathrm{low}}+O(1)\).

\textbf{Computing the prefixes.} In each band number columns outward from zero, left to right above the middle path and right to left below it. Count rows from zero at the outer edge. Thus original column \(j\) has heights \(h_j\) above and \(a-1-h_{j+1}\) below. Divide a column of height \(h\) at \(r=\lfloor h/2\rfloor\), with representative rows \(r-1,r\).

To compress a pair \(P,Q'\) in path order, choose one of the two adjacent sites. Add the other site to it, then add the sum back only if the chosen site originally held \(Q'\). This stores \(P+Q'\) on the chosen site and \(Q'\) on the other. Once the sum becomes the cumulative XOR \(Y\), expand the pair to \(Y+Q',Y\) in path order. If the chosen site originally held \(Q'\), add \(Y\) to the other site. Otherwise add \(Q'\) to the chosen site, then add its new value to the other site.

The following decoder order fixes the dependencies on each wire. First compress each row of a doubled boundary onto the left column. Prepare all turns in parallel. At each turn pair the departing half \(U_0,\ldots,U_{l-1}\) with the returning half \(V_{l-1},\ldots,V_0\) on the same rows, using the departing length on both sides at a height change. Apply all \(U_i\to V_i\), sweep \(V\) from \(l-1\) to 0, then repeat the horizontal gates. With addition denoting XOR, \(V_i\) now holds \(U_i+\sum_{j\ge i}(U_j+V_j)\). Thus the XOR of the entries at \(U_0,V_0\) passes the entire turn total to the prefix scan.

Scan from the middle path through the first unpaired half-column to the first representative. For each run of equal \(r\), compress the representative pairs onto row \(r-1\). The first sum includes the incoming prefix. Scan the sums horizontally in increasing column order, then expand the pairs.

\textbf{Shared column.} When the division rises from \(r\) to \(r'>r\) at local column \(j\), end the old run and start the new one in that same column. Since \(j\) is odd, the path follows increasing row indices. Expanding the old pair on rows \(r-1,r\) leaves the prefix on row \(r\). Apply \(i\to i+1\) for \(i=r,\ldots,r'-2\) in order. For \(r'=r+1\) the pairs share row \(r\) and this sweep is empty. Compress the new pair on rows \(r'-1,r'\) onto row \(r'-1\) to begin the next scan.

With the representative prefixes in place, complete all turns in parallel. Sweep from the updated \(U_0\) along \(U\). For each \(i>0\), add \(U_i\) to \(V_i\) only after updating \(U_i\). For incoming prefix \(C\), the return prefix on \(V_i\) is \(C+\sum_j U_j+\sum_{j\ge i}V_j\). Scan the last unpaired half-column directly, then expand any doubled boundary. The encoder reverses the gate order on each arm, keeping each CNOT direction unchanged.

\textbf{Depth of the stepped layout.} Count \(x\) in steps from the split on the middle path and set \(\Delta=0\) there. In each band set \(x=M+c\), using the actual length \(M\) of that arm's middle path and the outward column index \(c\). Both sites of a doubled row have the same \(c\). For band height \(h(c)\), take \(\Delta(u)\) to be the largest height from \(c(u)\) through \(\min\{c(u)+12,w-1\}\).

Read the decoder backward along gates sharing qubits. Horizontal scan edges now occur in decreasing column order. A chain entering at \(i\) can step out to \(i+1\), but no later edge of that scan touches \(i+1\). Successive edges used in the scan must be consecutive, so a chain leaving at \(j\) uses at most \(i-j+2\) gates, allowing for both endpoints. Representative pairs and doubled boundary pairs are disjoint within each compression or expansion, which costs \(O(1)\) gates per chain and preserves \(c\). Vertical connections stay in one column. Turn preparation and completion each visit at most one two-column group per chain because the groups are disjoint. The two rounded middle heights give at most four runs in all. Hence the outward excursion is at most six columns, so twelve suffice.

In an ordinary column set \(d=r\). In a shared column where \(r\) rises to \(r'\), set \(d=\min\{r',\max\{r,y\}\}\) at local row \(y\). Along the connection \(d=y\), so the same decreasing-edge argument bounds any part from \(z\) to \(z'\) by \(d(z)-d(z')+2\) gates. For \(r'=r+1\) the connection is empty. On the representative rows of a run, \(d\) differs from the division index of that run by at most one. Each turn has constant \(d\), since at a rise the paired return stops at the old division. Its sweep and parallel additions take at most \(d+O(1)\) gates along a chain.

For a chain from \(u\) to \(v\) in one band, the horizontal displacements and the drops in \(d\) telescope over the runs and connections to give at most \(x(u)-x(v)+d(u)-d(v)+O(1)\) gates. The two local scans add at most \(d(u)+d(v)+O(1)\). An unpaired half-column replaces a turn at either end, and a missing scan contributes zero. Thus the total is at most \(x(u)-x(v)+2d(u)+O(1)\), with \(2d(u)\le h(c(u))\le\Delta(u)\). A chain reaching the middle path continues at one gate per inward step up to constant endpoint effects. In the reversed middle scan a chain starting there can step outward only once. Even if it enters the first half-column, the scan within that half-column has already been read and it takes no part in turn preparation. Pairing the boundary sites on the middle path affects only a constant number of endpoint gates. This proves the bound required for \eqref{eq:15}.

At the three nominal step starts \(x=M,M+b/3,M+2b/3\), the heights are \(h_{\mathrm{low}},a/2,h_{\mathrm{high}}\), all up to constants. With \(h_{\mathrm{low}}=(a+b)/6+O(1)\), the corresponding values of \(h-x/2\) are \(0,(a-b)/3,2(a-b)/3\) up to constants. In \(\Delta\) each height increase occurs at most twelve columns earlier, changing the maximum by \(O(1)\). Thus \(J=O(1)\) and \(Q=M+b+h_{\mathrm{high}}+O(1)=7(a+b)/6+O(1)\). Take both widths in Appendix~\ref{sec:appendix-path} to be \(\lfloor Q/3\rfloor\) using the larger \(Q\) of the ends. The same omission works. In \eqref{eq:6}, the tail index is at least \(k\) throughout the last \(k\) turns since \(k=O(\sqrt n)\) and \(\lfloor n/2\rfloor\ge3k+6\) for large \(n\). Equation \eqref{eq:16} gives \(2n+7(a+b)/9+O(1)\), hence the coefficient \(14/9\) on a square.

\Needspace{10\baselineskip}

\section{Layouts for Every Data Size}\label{sec:appendix-size}

The complete patches of Appendix~\ref{sec:appendix-coefficients} have prescribed boundaries. Here we choose the sites to meet the data size exactly. Unused couplings may remain.

\Needspace{6\baselineskip}\textbf{Grid.} Choose a nearly square rectangle with \(n=ab+r\), where \(r\) counts the remaining sites. Let \(m=\lceil\sqrt n\rceil\), \(g=m^2-n\), and \(d=\lceil\sqrt g\rceil\). If \(d^2>g\) and \(m+d\) is even, increase \(d\) by one. Set \(a=m-d,\ b=m+d,\ r=d^2-g\). Then \(d<\sqrt{2m}+2\) and \(0\le r<4\sqrt{2m}+4\). For sufficiently large \(m\), \(12\le a\le b\le2a\) and \(r<h_{\mathrm{high}}\). If \(r=0\), the rectangle already contains all \(n\) sites and Appendix~\ref{sec:appendix-coefficients} applies directly.

If \(r>0\), then \(b\) is odd. Add the sites in column \(b\) on rows \(0,\ldots,r-1\). At row \(r-1\), enter the paired rows from the left and alternate across the two columns to the free end. Either parity of \(r\) works. Apply the paired-site transformation of Appendix~\ref{sec:appendix-coefficients} to these rows and reduce \(h_*\) by \(r/(2I)=o(1)\). Since \(a,b\sim m\), the adjusted height remains admissible. This balances the two areas to within two sites and changes the dependency bound by \(O(1)\). In both cases \(a+b=2m\), giving depth at most \(2n+(14/9)\sqrt n+O(1)\).

\textbf{Honeycomb and square--octagon lattices.} Take \(s=\lfloor\sqrt{3n}\rfloor\) blocks and use \(d=2\) and \(d=4\), respectively. Let \(h\) be the largest integer at most \(n/(2s)\) congruent to 1 modulo \(d\). Write \(n-2hs=2de+r\) with \(0\le r<2d\). Maximality gives \(0\le e<s\). Give the first \(e\) blocks half-length \(h+d\) and the rest half-length \(h\).

For a block of half-length \(t\) starting in column \(x=0,\ldots,s-1\), descend from 0 to \(1-t\) for even \(x\), or ascend from 1 to \(t\) for odd \(x\). Cross to column \(x+1\) and return. The two horizontal edges have residue 0 for even columns and 1 for odd columns modulo \(d\). Vertical joins between levels 0 and 1 connect disjoint blocks. Prepend levels \(r\) down to 1 in column zero if \(r>0\). This uses exactly \(n\) sites.

Now \(B=n/s+O(1)\) and \(W=2s-1\). Since each block length differs from the mean by \(O(1)\), the central join is within \(O(s)\) sites of the data midpoint. Each block has \(\Theta(s)\) sites, so shifting a bounded number of joins left suffices for \(R+\lfloor s/3\rfloor<n/2\). Equation \eqref{eq:17} gives excess \(2n/s+2s/3+O(1)=4\sqrt{n/3}+O(1)\).

For the finitely many sizes below the construction thresholds, use \(n\) consecutive sites of a vertical column and Theorem 1, increasing the additive constants. One site needs no gates. This completes the proof of Corollary 2.

\Needspace{10\baselineskip}

\section{Classical Synthesis Cost}\label{sec:appendix-synthesis}

Start with the path, schedule parameters and any block boundaries. Store the destination ranks in slot order. Simulate the \(O(n)\) alternating matchings on \(O(n)\) slots, recording each exchange by turn and center. Tabulate the selection threshold for each center at each end. In Appendix~\ref{sec:appendix-ancillas} the selected regions lie in disjoint segments, so the segment containing a center determines which threshold to test. Each comparison and selection takes constant time on words of \(O(\log n)\) bits.

Replace each exchange by at most three CNOTs, omitting moves of a formal zero at the ends. Generate the scans in their prescribed order, tracking the last use of each qubit. For Appendix~\ref{sec:appendix-ancillas}, one pass over the retained exchanges gives the first and last turns on each edge in \eqref{eq:12}. Evaluate \eqref{eq:13} once per edge. In all cases, append each gate to the list for its assigned layer. The scans and timing calculations take \(O(n^2)\) operations in total, since there are \(O(n)\) layers on \(O(n)\) qubits and each gate updates at most two qubit records. Conversely, each CNOT can introduce at most one new parity, so even with clean ancillas the output contains at least \(\binom n2\) gates. Thus generating and storing the explicit schedule takes \(\Theta(n^2)\) time and \(\Theta(n^2)\) words of space.

\textbf{Scheduling a fixed instance.} At each end, try delays \(S\) by bisection, counting turns from zero. At the tail reverse the turn order and the update direction. In the path search the tail width equals the head width plus \(n\bmod 2\), since the first reverse turn has no zero move for odd \(n\). For local width \(k\), use a window of \(w=\min(\lfloor n/2\rfloor-1,2k+\lfloor3\sqrt n\rfloor+6)\) turns. Start each trial afresh with the zero moves in the first \(k\) turns.

For fixed \(S\), close the selection under predecessors on both slots. Reject this trial if an extra zero move is required. Schedule the selected data exchanges and the encoder as early as possible and recompute the release time \(T_i\) of each wire \(i\). Reject the trial if \(\max_i T_i>S+2w\). Otherwise all deadlines beyond the window hold. Within it, a retained center \(c\) in turn \(t\) updates \(c+d\) first, then \(c-d\), where \(d=\pm1\). Require \(T_c,T_{c+d}\le S+2t\) and \(T_{c-d}\le S+2t+1\) for existing wires. If any deadlines fail, add all violating exchanges and repeat from predecessor closure at the same \(S\). Otherwise accept \(S\). Successful delays \(S_0,S_1\) certify depth at most \(2(n+1)+S_0+S_1\) by the retained two-layer clock. The test certifies feasibility only.

For a known output permutation, a selected SWAP on two previously untouched wires at either end can use two identical CNOTs. The first exposes the pair and the second restores the inputs, equivalent to relabeling them before the SWAP. Track both end permutations. On a complete \(9\times9\) square--octagon patch, the flat split at level 18 gives 1374 layers and 424203 CNOTs. Keeping the midlines at 8 and 26, lower the boundary from 18 to 14 in columns 11 through 16 only. Each affected column pair still crosses at residues 1 and 2 on its odd column. With \(R=300\) and \(k_0=16\), the depth falls to 1361 layers while the count rises to 425094. Requiring path reversal instead gives 1363 layers for the shifted boundary.

\textbf{Path selection.} Join a dummy vertex to all remaining vertices, enforce degree two and eliminate subtours. Remove the dummy from each spanning cycle to obtain a path. Stop at eight paths, exhaustion of the search space or 64 solver calls per graph. Reaching the budget without a path leaves existence unresolved. For each path and block size cap, weighted interval scheduling maximizes the total interior vertex count of disjoint blocks. Rank decompositions by compressed path distances and half-block lengths and try the best per path. If fitting fails, discard that candidate and retain the line schedule.

We deleted each vertex or edge separately from complete \(5\times5\) honeycomb and \(3\times3\) square--octagon patches. All 332 graphs yielded paths. The search found eight paths in 281 cases and exhausted the remaining 51 searches with fewer. Solver calls per graph had median 16 and maximum 29, below the budget. Replaying the stored order with the same line fallback, we compared the first path with the best of up to eight including the first. Depth fell in 144 cases. Over all 332 cases, the mean saving was 0.87 CNOT layers, the median zero and the maximum six. The quadratic output cost excludes path search and repeated schedule selection.

The accompanying software generates representative circuits for the line and all three lattice families. A separate verifier propagates the binary labels and checks hardware adjacency, disjoint gates within each layer, coverage of all pairs, the output permutation and restoration of clean ancillas. The synthesis cost excludes verification and file serialization.

\Needspace{10\baselineskip}

\section{Depth Lower Bound for Chains of Hamiltonian Blocks}\label{sec:appendix-lower}

\textbf{Proof of Theorem 4.} In path order \(1,\ldots,n\), vertex \(i\) and its initial row \(e_i\) correspond to \(Q_{i-1}\) and \(q_{i-1}\) in Section~\ref{sec:model}. Let \(P\) consist of block endpoints and vertices outside blocks. We use only two facts. No edge joins opposite sides of any \(p\in P\). Consecutive members of \(P\) span at most \(B\) vertices including both endpoints, just two at a direct join.

Consider a depth-\(d\) circuit covering all pairs. Serialize each layer in any order, preserving all rows written since the gates are disjoint. Let \(W_T(t)\) be the binary span of all rows seen on sites in \(T\) through gate \(t\), including their initial singletons, and write \(W_T\) for the final history. Only a gate entering \(T\) can increase its history rank. It adds its control row to the span, since the old and new target rows differ by that row.

\textbf{Four directions at one vertex.} Fix \(p\in P\) with strict left and right sides \(X,Y\). Let \(a\) count indices \(i\in X\) with \(e_i\notin W_Y\), and \(b\) count \(j\in Y\) with \(e_j\notin W_X\). Both \(Y\cup\{p\}\) and \(Y\) gain at least \(|X|-a\) independent singletons from \(X\) beyond their initial spans. Hence at least \(|X|-a\) gates of each type \(X\to p\) and \(p\to Y\) increase the respective history ranks. Similarly at least \(|Y|-b\) gates of each type \(Y\to p\) and \(p\to X\) increase the corresponding ranks. All four types use \(p\), so they occupy at least \(2(n-1-a-b)\) distinct layers.

For \(a,b>0\), the \(ab\) pairs between the missing sets can appear only at \(p\). An occurrence in \(X\) would put \(e_j\) in \(W_X\) by adding \(e_i\), and similarly for \(Y\). Among the gates counted above, those targeting \(p\) produce linearly independent outputs. Each lies outside a prior history containing every earlier row at \(p\), regardless of the input side. The forced pairs have even weight on \(a+b\) coordinates, so at most \(a+b-1\) of their first writes overlap the count. Thus
\begin{equation}
\begin{aligned}
d&\ge 2(n-1-a-b)+ab-(a+b-1)\\
 &=2n-10+(a-3)(b-3).
\end{aligned}
\label{eq:18}
\end{equation}

If \(d\ge 2n-10\), the coverage bound follows. Otherwise \(\min(a,b)\le2\) at every position, including when either count vanishes. Assign a right arrow if \(a\le2\) or a left arrow if \(b\le2\), breaking ties arbitrarily but pointing \(1\) right and \(n\) left. Some consecutive \(p<q\) in \(P\) therefore point toward each other.

\textbf{Inputs to the interval.} Put \(I=[p,q]\), with width \(w\le B\) and exterior sides \(X=[1,p-1]\), \(Y=[q+1,n]\). Define \(A=\{i\in X:e_i\notin W_Y\}\) and \(J=\{j\in Y:e_j\notin W_X\}\). Now write \(a=|A|\), \(b=|J|\). All \(ab\) target pairs in \(A\times J\) must occur in \(I\) by the same singleton argument.

At \(p\), the arrow guarantees that at least \(|X|-2\) singletons from \(X\) belong to the history strictly to its right. At least \(|Y|-b\) from \(Y\) belong to \(W_X\). The four directions thus require at least \(2(n-w-2-b)\) rank increases at \(p\), and symmetrically \(2(n-w-2-a)\) at \(q\).

Set \(x=n-w-2-d/2\). Then \(a,b\ge x\). Inputs from \(X\) that fail to increase the history rank of \(I\cup Y\) number at most \(2(b-x)\), the remaining layers at \(p\). Inputs from \(Y\) have the analogous allowance \(2(a-x)\) at \(q\). The two endpoints may operate concurrently.

Let \(U\) be the span of the target pairs and \(V(t)\) the span of the current rows in \(I\). Set \(K(t)=V(t)\cap U\). Initially \(K(0)=\{0\}\). Internal and outgoing gates preserve \(V\). For an input from \(X\) with control row \(y\), let \(W\) be the history of \(I\cup Y\) just before the gate. Mark it if \(y\in W+U\), and use the symmetric rule from \(Y\). Since \(V_{\rm new}\subseteq V_{\rm old}+\langle y\rangle\), any vector in \(K_{\rm new}\) outside \(K_{\rm old}\) equals \(v+y\) with \(v\in V_{\rm old}\subseteq W\), forcing a mark. Any two such vectors sum into \(K_{\rm old}\). Thus each mark adds at most one dimension to the span of successive \(K(t)\).

Marks with \(y\in W\) use the remaining layers counted above. Every other mark increases \(\dim(W\cap U)\) by one, since \(y\) differs from a vector of \(U\) by an element of \(W\) and lies outside \(W\). For inputs from \(X\), the initial history already contains the singletons indexed by \(J\), so \(U\) contributes at most \(a\) dimensions modulo that history. The other side contributes at most \(b\). The total number of marks satisfies \(M\le 2(b-x)+2(a-x)+a+b=3(a+b)-4x\).

\textbf{Pairs per segment.} A space of dimension \(k\) contains at most \(f(k)=\lfloor(k+1)^2/4\rfloor\) target pairs. Regard them as edges of a bipartite graph. In a component on \(v\) vertices the edge vectors have rank \(v-1\) since a spanning tree gives independent vectors and all edges have even weight. There are at most \(\lfloor v^2/4\rfloor\) edges by multiplying the two part sizes. Component ranks add, and \(f\) is superadditive because \(f(0)=0\) and its successive differences are nondecreasing.

Set \(h=w+1\). Partition the gate sequence into an initial segment with \(z=M\bmod h\) marks followed by segments with \(h\) marks each. In the initial segment the spaces \(K(t)\) together span at most \(z\) dimensions, allowing at most \(f(z)\le hz\) targets. Each later segment starts with at most \(w\) dimensions and gains at most \(h\), allowing at most \(f(2h-1)=h^2\) targets. Every physical occurrence in \(I\) of a target belongs to the current \(K(t)\). Summing gives \(ab\le hz+(M-z)h=hM\).

If \(x\ge3h\), then \(a,b\ge x\) and the bound on \(M\) imply \(0\le(a-3h)(b-3h)\le9h^2-4hx<0\). Hence \(x<3(w+1)\), or \(d>2n-8w-10\). Integrality gives \(d\ge2n-8B-9\). In a circuit recovering singletons, every target row of the final layer ends as a singleton. No pair first appears in that layer, so the preceding \(D(G)-1\) layers of an optimal circuit already cover all pairs. This proves \(D(G)\ge2n-8B-8\).
\end{document}